# Print-ready by design: concurrent optimization of topology and continuous-fiber toolpaths with a neural field

Tao Xu, Xiaodong Huang[*]

*School of Engineering, Swinburne University of Technology, Hawthorn, VIC 3122, Australia*

[*]Corresponding author: X. Huang, e-mail: xhuang@swin.edu.au

**Abstract**

Continuous fiber-reinforced composites combine high stiffness with low weight, and topology optimization can make such structures even more efficient. However, in most studies, the topology is optimized first, and the fibers, which carry most of the load, are laid out only afterward. Optimizing both together is difficult, because gradient-based methods rely on small changes, whereas a fiber either exists or does not. In this study, we present a concurrent optimization of topology and continuous-fiber toolpaths in which entire fibers are relaxed, as density-based topology optimization relaxes material. Each fiber starts smeared and narrows to its final width with a constant amount of material, while the topology sharpens to solid and void at the same pace. Three manufacturing constraints are considered during the optimization: a fiber budget to limit the use of costly fiber, a minimum spacing to keep fibers from overlapping, and a minimum turning radius to keep them from folding or breaking. The toolpaths are contours of a neural field, which can move neighboring fibers together, while a traditional density-based method optimizes the matrix. Numerical results show that the MBB beam optimized with the concurrent method is about 10% stiffer than the design obtained by optimizing the topology first and then the fibers. An L-bracket is 26% stiffer with optimized toolpaths than with boundary offsets of equal length, and 286% stiffer than with lines at ±45°. All concurrent designs are print-ready: every fiber becomes one toolpath while meeting the fiber budget, minimum spacing, and turning radius.

## 1. Introduction

Continuous fiber-reinforced composites combine high stiffness with low weight. Additive manufacturing offers a new route to fabricate them, as a printer can place continuous fibers along curved toolpaths that can be designed freely [1–4]. The shape of a structure and the paths of its fibers thus both become design variables. Topology optimization, which finds the best distribution of material in a given domain [5,6], is well suited to exploit this freedom and has been applied to fiber-reinforced structures in many forms [7]. Since a fiber carries load only along its own direction, the optimal topology of a structure depends on its toolpaths and vice versa, and the two should be optimized together.

However, the printing process imposes strict requirements. A fiber must be continuous, maintain a minimum distance from its neighbors, and not turn so sharply that it folds [2] or breaks [8]. Most methods therefore leave the toolpaths to post-processing [7,9]. The topology is first optimized with an isotropic material or together with a field of fiber directions [10,11], and the toolpaths are then derived from the result, for example as streamlines [12] or stripe patterns [13]. This keeps each step simple and allows the manufacturing constraints to be imposed on the toolpaths of a given topology [14,15]. Many concurrent methods go further and optimize the topology together with a scalar field, such as a level-set or stream function, whose contours will become the toolpaths [16,17]. They can control spacing and curvature [18], and even the locations of the fiber ends [19]. For the fibers, however, these methods still rely on post-processing, because the fibers appear only when the contours are extracted after the optimization [19–22], as in de-homogenization [23,24]. Until then, the analysis relies on homogenized properties.

Optimizing the topology first, for an isotropic material, reverses the roles of fiber and matrix, because the layout is tailored to the matrix, and the fiber, the main load-bearing constituent, has to follow it. Material is then placed where the matrix alone would need it, even if no fiber can run there. This order does not lead to the optimum, as the comparisons in [9,16] show. If the topology is optimized together with a field of fiber directions instead, the final design may be less stiff than predicted. Three such designs in the literature [25] were found to be 43 to 56% more compliant once the toolpaths were included. With homogenized fiber, the width of a member may also not accommodate an integer number of fibers, which leaves small gaps [21].

Ideally, the layout of the matrix would adapt to the fibers, which carry most of the load. This requires the fibers themselves to be included in the optimization, which only a few methods have attempted. Geometry projection methods optimize bars, each of which represents a cluster of fibers [26,27]. Full-scale methods, which resolve every fiber, follow two approaches. In the first, the fiber content changes gradually. Li et al. [28] drive the fiber content of every element to 0 or 1 while the topology forms, doubling the sharpness of a Heaviside projection every 100 iterations. This produces evenly spaced fibers, although their paths break or cross in places and are joined in post-processing. In Xu et al. [29], a continuous fiber along the boundary is derived from the density field. In the second approach, introduced by Ren et al. [9], the sharpness of the projection is high and fixed, and the fibers are discrete from the start [25,30,31]. Horizontal, vertical, and random initial orientations lead to clearly different designs in [9]. Each method enforces some of the manufacturing constraints, such as those on width and continuity [30] or on curvature [25]. With the widest fibers, the designs in [25] are up to 6% stiffer than with toolpaths from post-processing. Both approaches face the same difficulty. Gradient-based optimization relies on small, continuous changes, whereas a discrete fiber either exists or does not, and passes a void on one side or the other. Neither approach lets a fiber form gradually and as a whole, because the first works element by element and the second starts from discrete fibers.

For the distribution of material, topology optimization has long solved this problem by the relaxation of design variables [5,6]. In this study, the fiber is treated in a similar way. Each fiber is relaxed, starting as a smeared ribbon that is thin and wide enough to reach its neighbors, and gradually narrows to its final width while its cross-sectional area remains constant. To our knowledge, this is the first method that takes each fiber as a whole, with a constant amount of material, from smeared to discrete together with the topology. Spacing and fiber volume can therefore be constrained from the start. The turning radius is constrained once the fibers begin to form. Smeared fibers can still move and reconnect, and new ones can grow, so their number and routes result from the optimization. Because topology and toolpaths are optimized concurrently, the matrix can still grow wherever fibers lack space. The term print-ready by design means that no fiber ends inside the matrix or leaves it and that every optimized fiber becomes one toolpath, with the manufacturing constraints considered during the optimization. The toolpaths can thus be extracted with a change in compliance of at most 1% and written directly as G-code for a continuous-fiber printer.

Matrix and fibers require different optimizers. With the toolpaths fixed, the relaxed compliance problem is convex in the density, so a classical optimizer [32] solves it efficiently and reliably. A neural network would make it non-convex [33]. The toolpath problem, in contrast, is inherently non-convex, and where fibers lie close together, none of them can move without its neighbors. We therefore define the fibers as contours of a neural field [19,34,35], a function represented by a neural network. The weights of the network are shared by the entire field, so one update moves neighboring fibers together, whereas the coefficients of a spline or the nodal values of a mesh each move only a short segment of a fiber. The network is trained on the design problem itself without data. Both optimizers minimize the compliance of the same structure under the same manufacturing constraints.

This paper makes three main theoretical contributions:

(i) Entire fibers are relaxed, as topology optimization relaxes material. Stiffness, fiber volume, and spacing are derived from one count of the fibers, so a fiber that adds stiffness also consumes the fiber budget and occupies space.

(ii) Matrix and fibers become discrete at the same pace. The sharpness of the projections is usually raised on a schedule [36]. Here, one number prescribes how far matrix and fibers still are from a discrete design, and the sharpness follows, as the load does in displacement control. This rule needs only the projected fields and is not limited to fiber.

(iii) A density-based method for the matrix and a neural network for the toolpaths are coupled in one loop, which starts from toolpaths along the principal stress directions and considers the manufacturing constraints during the optimization.

The remainder of this paper is organized as follows. Section 2 states the problem and derives the manufacturing constraints. Section 3 describes the optimization and the extraction of the toolpaths. Section 4 presents three numerical examples: a double-clamped beam, a Messerschmitt–Bölkow–Blohm (MBB) beam, and an L-bracket. Section 5 concludes the paper.

## 2. Concurrent formulation of topology and toolpaths

This section introduces the concurrent formulation. The optimization has two unknown fields on one planar domain $\Omega$: the density $x$, which describes the topology, that is, the layout of the matrix with the fibers embedded in it, and the path function $\psi$, whose contours are the toolpaths. Along each toolpath the printer lays one continuous fiber. Both fields start relaxed, with intermediate densities and smeared fibers, and become discrete in steps that we call levels (Section 3.3).

We state the problem (Section 2.1), describe the toolpaths as contours of the path function (Section 2.2), and introduce a linear material model for density and fiber (Section 2.3). Because this model does not favor discrete designs by itself, both fields are projected (Section 2.4). The projected fibers are then counted (Section 2.5), and the manufacturing constraints follow from this count (Section 2.6). The double-clamped beam of Section 4.1 serves as the example in most figures.

### *2.1. Problem statement*

This study aims to maximize the stiffness (i.e., to minimize the compliance) of a structure that is made by continuous-fiber 3D printing from given amounts of matrix and fiber. The structure consists of continuous fibers of width $w$ embedded in a matrix (Fig. **1**(a)).

Three manufacturing constraints are considered:

(i) Fiber budget: the amount of fiber in the matrix is limited, as fiber is costly.

(ii) Spacing: the center lines of neighboring fibers are at least $h$ apart, so that the fibers do not overlap and are bonded by the matrix between them.

(iii) Turning radius: no fiber turns with a radius below $R$, because a fiber that turns too sharply folds [2] or breaks [8].

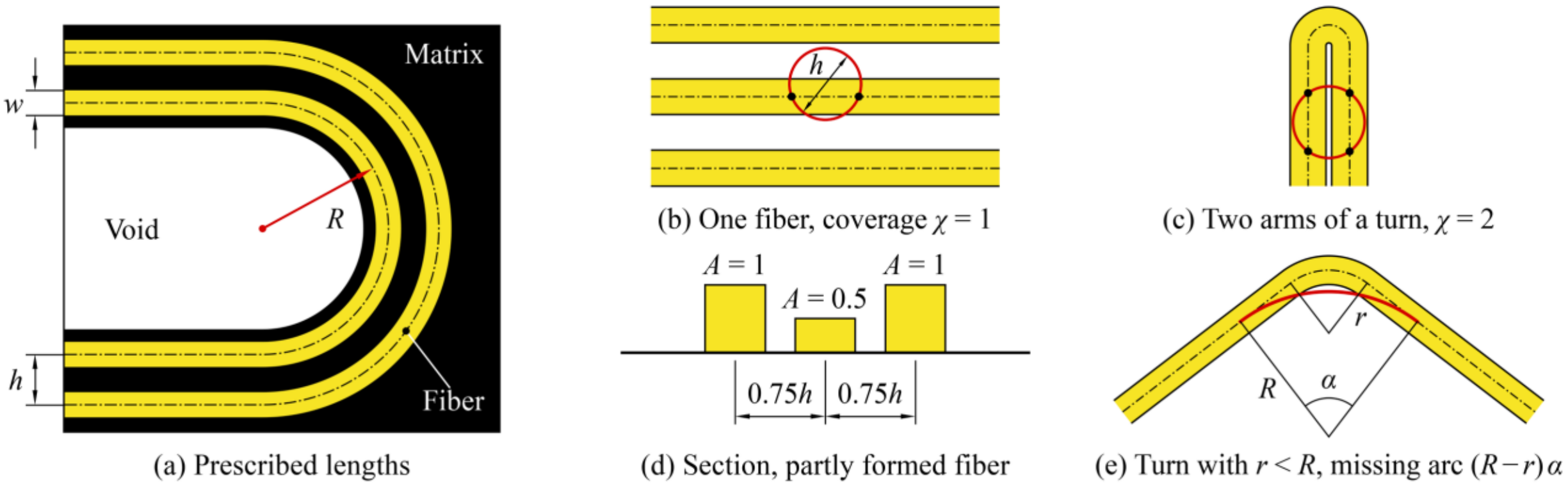

**Fig. 1.** Quantities of the design problem. (a) Lengths prescribed by manufacturing: fiber width $w$, minimum spacing $h$ between center lines (dash-dotted), and minimum turning radius $R$. (b), (c) Coverage $\chi$, half the number of points (black) at which a circle of diameter $h$ (red) meets the center lines. It measures the fiber budget and, in the constraint $g_{\mathrm{s},e}$ of Eq. (1), the spacing. (d) Section through three fibers, the middle one only half formed. Its relative cross-section $A$ is 0.5, and it needs less space (Section 2.6). (e) A turn of radius $r$ below $R$ lacks the arc $(R - r)\alpha$, and the constraint $g_\kappa$ adds up these arcs. Red: the arc of radius $R$.

The domain is discretized into $N$ finite elements of equal size. The density is described by one design variable $x_e$ per element, and the path function by the parameters $\Theta$ of a neural network and the values $c_i$ that $\psi$ takes on the free edges of the domain. The optimization problem is formulated as

$$
\begin{aligned}
&\text{find:} \quad x_e,\ \Theta,\ c_i \\
&\text{min:} \quad C = \mathbf{F}^{\mathsf{T}}\mathbf{U} = \mathbf{U}^{\mathsf{T}}\mathbf{K}\,\mathbf{U} \\
&\text{s.t.:} \quad
\begin{cases}
\mathbf{K}\,\mathbf{U} = \mathbf{F} \\
\dfrac{1}{N}\displaystyle\sum_{e=1}^{N} \hat{x}_e \le V_0 \\
\dfrac{1}{N}\displaystyle\sum_{e=1}^{N} \dfrac{w}{h}\,\chi_e \le V_{\mathrm{f}}\,V_0 \\
g_{\mathrm{s},e} \le 0 \\
g_\kappa \le 0 \\
0 \le x_e \le 1, \quad e = 1, \dots, N
\end{cases}
\end{aligned}
\tag{1}
$$

where $C$ is the compliance, $\mathbf{U}$ the displacement vector, $\mathbf{F}$ the load vector, and $\mathbf{K}$ the global stiffness matrix. The first inequality limits the volume of the matrix together with the fibers embedded in it. $\hat{x}_e$ is the physical density, which follows from the design variables by filtering and projection (Section 2.4), and $V_0$ is the volume fraction of the structure in the domain.

The next three are the manufacturing constraints (i) to (iii). The fiber budget is given by the volume fraction $V_{\mathrm{f}}$ of the fiber in the structure. The fibers are counted by the coverage $\chi$, which is 1 in the lane of width $h$ along a fiber and 0 beside it (Section 2.5). $\chi_e$ is its mean over the element. A fiber fills the share $w/h$ of its lane, so that $w\chi_e/h$ is the fiber volume fraction of the element. The constraint $g_{\mathrm{s},e}$ controls the spacing through the same count, and $g_\kappa$ limits the turns with a radius below $R$. Both are derived in Section 2.6.

### *2.2. Continuous toolpaths as contours of a path function*

The toolpaths have to be continuous, and the distance between them has to be controlled during the optimization. If every toolpath were described separately, it would have to be checked against all others, and a field of directions does not determine the distance between the toolpaths. All toolpaths are therefore described by one scalar function, the path function $\psi$. The toolpaths are its contours at integer values (Fig. **2**(a)), so that the gradient of $\psi$ gives the distance between them. They are defined as

$$\mathcal{T}_n = \{\mathbf{x} \in \Omega \mid \psi(\mathbf{x}) = n\}, \qquad n \in \mathbb{Z} \tag{2}$$

where $\mathbf{x}$ is the position and $\Omega$ the design domain. The orientation angle $\theta$ of a toolpath, the distance $s$ to the next one, and the curvature $\kappa$ follow from the derivatives of $\psi$ as

$$\begin{cases} \theta = \mathrm{atan2}(-\psi_x,\, \psi_y) \\ s = \dfrac{1}{|\nabla\psi|} \\ \kappa = \dfrac{\psi_{xx}\,\psi_y^2 - 2\,\psi_x\,\psi_y\,\psi_{xy} + \psi_{yy}\,\psi_x^2}{\left(\sqrt{\psi_x^2 + \psi_y^2}\right)^3} \end{cases} \tag{3}$$

where the subscripts $x$ and $y$ denote partial derivatives with respect to the coordinates (Fig. **2**(a)). The distance is thus known at every point and can be constrained during the optimization (Section 2.6). Another advantage is that the contours of one scalar function neither cross nor end inside the domain. If $\psi$ is also constant along every free edge of the domain, they do not end there either, and a fiber is either closed or starts and ends where the structure is clamped. Continuity is thus built into the path function. Only the voids inside the domain require a constraint, namely the one on the spacing, which guides the fibers around them (Section 2.6). Contours of a scalar field have been used as toolpaths before [9,14,19,21]. Here each of them also represents one fiber at every level of the optimization, with its own share of stiffness, fiber volume, and space (Section 2.5).

If $\psi$ could take arbitrary values on the free edges, contours could leave the domain there, and the fibers would be cut. A penalty would only discourage this. Instead, the condition is built into the path function, so that $\psi$ is constant on every free edge regardless of the output of the network (Fig. **2**(c)–(e)). Fig. **3** illustrates the construction for a domain with a prescribed hole. The path function is composed as

$$\psi(\mathbf{x}) = \sum_i c_i\, \gamma_i(\mathbf{x}) + d(\mathbf{x})\, \varphi_\Theta(\mathbf{x}) \tag{4}$$

The first term sets the values on the edges. It equals $c_i$ on the free edge $\Gamma_i$ (Fig. **3**(a)) and passes smoothly from one edge to the other, because the functions $\gamma_i$ solve Laplace’s equation (Fig. **3**(b))

$$\begin{cases} \nabla^2 \gamma_i = 0, & \text{in } \Omega \\ \gamma_i = \delta_{ij}, & \text{on } \Gamma_j \\ \mathbf{n} \cdot \nabla\gamma_i = 0, & \text{on } \Gamma_0 \end{cases} \tag{5}$$

where $\Gamma_0$ is the rest of the boundary (clamped edges and planes of symmetry), $\mathbf{n}$ its normal, and $\delta_{ij}$ the Kronecker delta. The second term carries the neural field $\varphi_\Theta$, which forms the toolpaths inside the domain. The function $d$ makes this term vanish on the free edges. It is a smooth approximation of the distance from them (Fig. **3**(c)), because the kinks of the exact distance would cause kinks in the fibers. It is computed from an auxiliary field $\tilde{d}$ [37] as

$$\begin{cases} d = -h \ln \tilde{d}, & \text{in } \Omega \\ \tilde{d} - h^2 \nabla^2 \tilde{d} = 0, & \text{in } \Omega \\ \tilde{d} = 1, & \text{on every } \Gamma_i \\ \mathbf{n} \cdot \nabla \tilde{d} = 0, & \text{on } \Gamma_0 \end{cases} \tag{6}$$

Near a straight edge at $y = 0$, for example, this gives $\tilde{d} = \mathrm{e}^{-y/h}$ and therefore $d = y$. For any $\varphi_\Theta$, $\psi = c_i$ holds on $\Gamma_i$ [38], and the contours end only at $\Gamma_0$ (Fig. **3**(d)). The constants are optimized together with the network, because they determine how many fibers run through the structure. At least as many fibers run between two free edges as there are integers between their constants. For instance, there are two such fibers in the right half of the double-clamped beam (Fig. **2**(a)), where $c_1 = -1.38$ and $c_2 = 0.78$ enclose the integers $-1$ and $0$. These two contours run from one side to the other through the narrowest point of the structure. All others turn back.

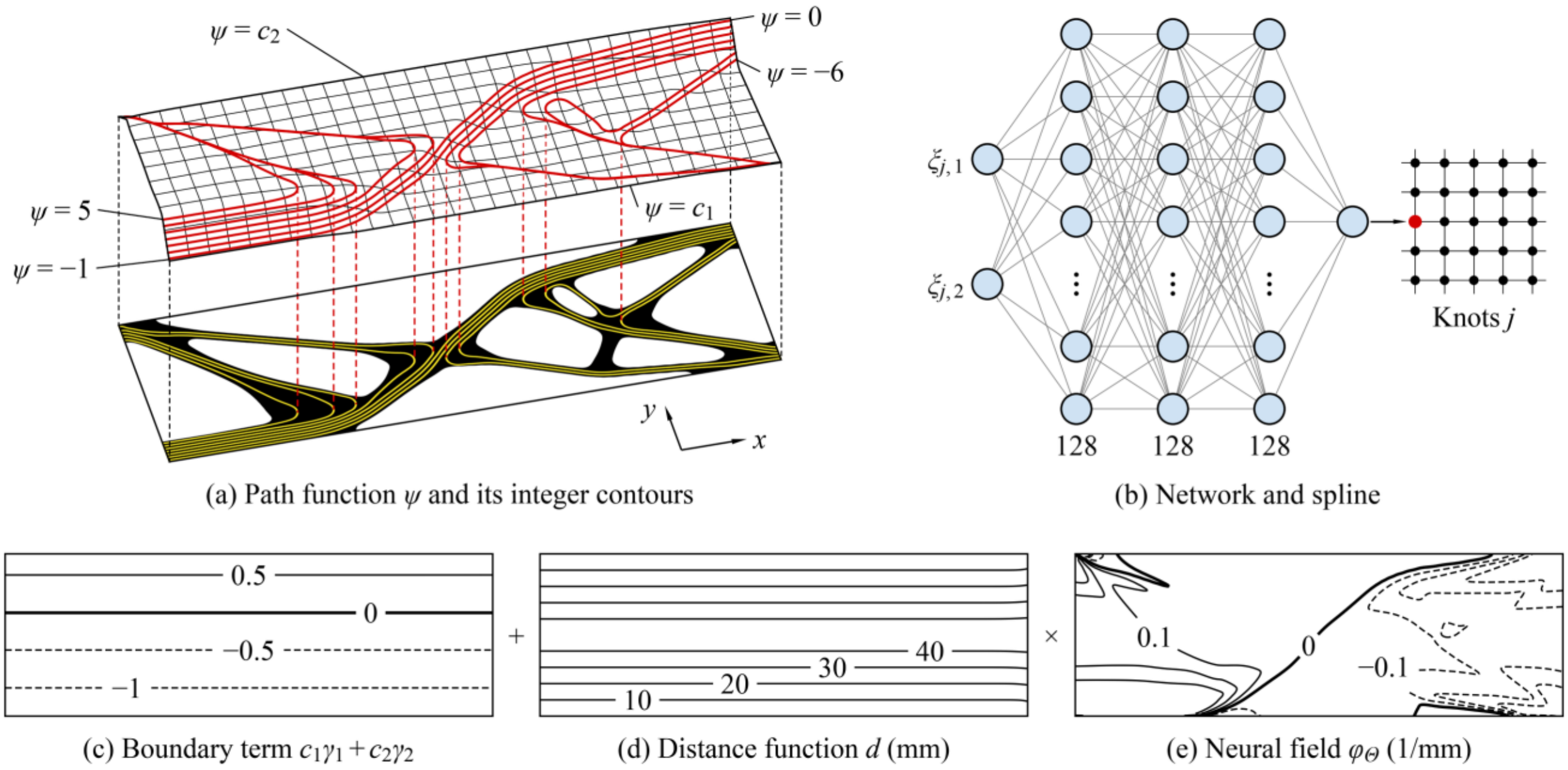

**Fig. 2.** Illustration of the path function. (a) The surface $\psi$ with its integer contours (red). Projected onto the plane, they are the fibers of the structure. (b) The network supplies the coefficient of the spline at every knot. (c)–(e) The terms of Eq. (4). Dashed: negative values.

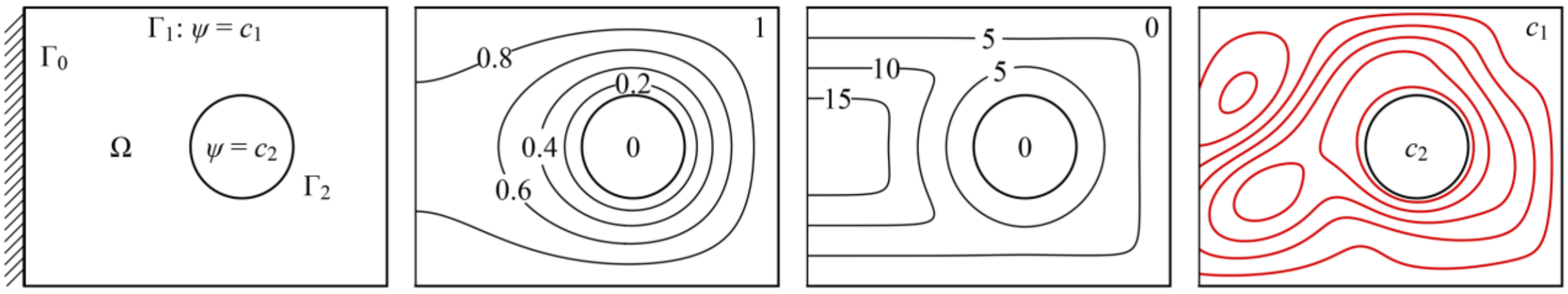

(a) Edges of the domain

(b) Boundary function $\gamma_1$

(c) Smooth distance $d$ (mm)

(d) Path function $\psi$, any $\varphi_\Theta$

**Fig. 3.** Construction of the path function on a domain with a prescribed hole. (a) Free edges $\Gamma_1$ (three sides) and $\Gamma_2$ (hole), and clamped edge $\Gamma_0$. (b) Boundary function $\gamma_1$ of Eq. (5), which is 1 on $\Gamma_1$ and 0 on $\Gamma_2$. (c) Smooth distance $d$ from the free edges, Eq. (6). (d) Integer contours of $\psi$ (red) for $c_1 = 0.45$, $c_2 = 5.5$, and an arbitrary field $\varphi_\Theta$. Five of them pass between the hole and the outer edge.

The field $\varphi_\Theta$ comes from a neural network, because closely spaced fibers can only move together (Section 1). A network alone, however, would leave the finest detail of the toolpaths uncontrolled. It therefore supplies the coefficients of a cubic B-spline (Fig. **2**(b)), and $\varphi_\Theta$ is written as

$$\varphi_\Theta(\mathbf{x}) = \sum_j B_j(\mathbf{x})\, \mathsf{NN}(\mathbf{x}_j; \Theta) \tag{7}$$

where $\mathsf{NN}$ is the output of the network with the parameters $\Theta$, and $B_j(\mathbf{x})$ is the product of two cubic B-spline basis functions, one for each coordinate, centered at the knot $\mathbf{x}_j$. The knots are $h$ apart, and at a plane of symmetry their coefficients are mirrored. The spline gives continuous directions and curvatures at every point, and its finest detail is set by $h$. The constraints are evaluated at intervals of at most $h/8$, which resolve this detail. The network has three hidden layers of 128 neurons. It takes the coordinates $\boldsymbol{\xi}_j$ of a knot, centered and divided by half the longer side of the domain so that they lie between −1 and 1, and returns the coefficient of this knot as

$$\begin{cases} \mathbf{z}^{(0)} = \boldsymbol{\xi}_j \\ \mathbf{z}^{(l)} = \mathsf{SiLU}(\mathbf{W}^{(l)}\, \mathbf{z}^{(l-1)} + \mathbf{b}^{(l)}), \;\; l = 1,2,3 \\ \mathsf{NN}(\mathbf{x}_j; \Theta) = (\mathbf{W}^{(4)}\, \mathbf{z}^{(3)} + \mathbf{b}^{(4)})/h \end{cases} \tag{8}$$

with $\mathsf{SiLU}(z) = z/(1 + \mathrm{e}^{-z})$. $l$ is the index of the layer. The set of parameters $\Theta = \{\mathbf{W}^{(l)}, \mathbf{b}^{(l)}\}$ contains the design variables of the network. The network is trained without data, because its loss function is built from the design problem itself (Section 3.2).

### *2.3. Material model*

The stiffness of an element depends on its density and on the fiber it contains. Both enter through a linear model, in which density and fiber content keep their physical meaning as volume fractions [39]. The global stiffness matrix is assembled from the element stiffness matrices

$$\mathbf{K}_e = \int_{\Omega_e} \mathbf{B}^{\mathsf{T}}\, \mathbf{D}_e\, \mathbf{B}\, \mathrm{d}\Omega \tag{9}$$

with the element domain $\Omega_e$, the strain–displacement matrix $\mathbf{B}$, and the elasticity matrix $\mathbf{D}_e$ of the element. The fiber occupies the share $w/h$ of its lane, and the matrix fills the rest. The fiber content of the material in element $e$ is therefore

$$f_e = \frac{w}{h} \frac{\int_{\Omega_e} \hat{x} \min(\chi, 1)\, \mathrm{d}\Omega}{\int_{\Omega_e} \hat{x}\, \mathrm{d}\Omega} \tag{10}$$

with $\hat{x}$ interpolated between the centers of the elements. The weight $\hat{x}$ counts only the fiber inside the matrix. The coverage is limited to 1 here, so that a second fiber in the same lane adds no stiffness. That fiber still consumes the fiber budget and violates the spacing constraint, so it offers no benefit to the optimizer. Every fiber represents its entire lane, so the coverage is close to 1 between closely spaced fibers as well (Fig. **4**(a) and (b)). The engineering constants for a fiber content $f$ follow from the rule of mixtures as

$$\begin{cases} E_1 = f\, E_{\mathrm{f1}} + (1 - f)\, E_{\mathrm{m}} \\ \nu_{12} = f\, \nu_{\mathrm{f12}} + (1 - f)\, \nu_{\mathrm{m}} \\ \dfrac{1}{E_2} = \dfrac{f}{E_{\mathrm{f2}}} + \dfrac{1 - f}{E_{\mathrm{m}}} \\ \dfrac{1}{G_{12}} = \dfrac{f}{G_{\mathrm{f12}}} + \dfrac{1 - f}{G_{\mathrm{m}}} \end{cases} \tag{11}$$

where the subscripts f and m denote the fiber and the isotropic matrix with $G_{\mathrm{m}} = E_{\mathrm{m}}/(2 + 2\nu_{\mathrm{m}})$. The indices 1 and 2 denote the directions along and across the fiber. In these axes the elasticity matrix for plane stress is

$$\begin{cases} \mathbf{D}^0(f) = \begin{bmatrix} Q_{11} & Q_{12} & 0 \\ Q_{12} & Q_{22} & 0 \\ 0 & 0 & Q_{66} \end{bmatrix} \\ Q_{11} = \dfrac{E_1}{1 - \nu_{12}\nu_{21}} \\ Q_{22} = \dfrac{E_2}{1 - \nu_{12}\nu_{21}} \\ Q_{12} = \dfrac{\nu_{12}E_2}{1 - \nu_{12}\nu_{21}} \\ Q_{66} = G_{12} \end{cases} \tag{12}$$

with $\nu_{21} = \nu_{12}E_2/E_1$. The elasticity matrix of the element is

$$\mathbf{D}_e = \hat{x}_e\, \mathbf{T}^{\mathrm{T}}(\theta_e)\, \mathbf{D}^0(f_e)\, \mathbf{T}(\theta_e) \tag{13}$$

where $\theta_e$ is the orientation angle of the fibers in the element (Fig. **4**(c), Section 2.5) and $\mathbf{T}$ the rotation matrix

$$\mathbf{T}(\theta) = \begin{bmatrix} \cos^2\theta & \sin^2\theta & \cos\theta \sin\theta \\ \sin^2\theta & \cos^2\theta & -\cos\theta \sin\theta \\ -2\cos\theta \sin\theta & 2\cos\theta \sin\theta & \cos^2\theta - \sin^2\theta \end{bmatrix} \tag{14}$$

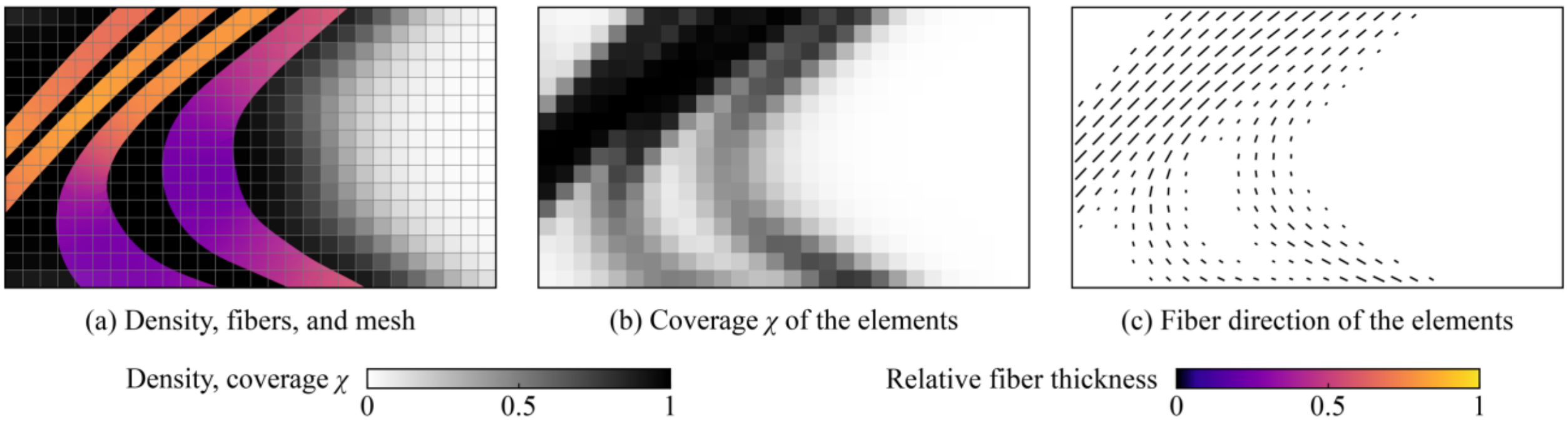

**Fig. 4.** From the two fields to the finite elements (double-clamped beam, level 5, beside the joint of the diagonals). (a) Density, fibers, and mesh. The color of a fiber gives its thickness relative to the final one. (b) Coverage. (c) Fiber direction. The length of the lines shows the amount of fiber.

In this study, the linear material model is used for the Young’s modulus of matrix and fibers, that is, without penalization. The stiffness of an element is thus proportional to its density, and a smeared fiber contributes along its direction in proportion to its amount of material. This avoids the unclear physical meaning of a penalized stiffness of matrix and fibers. Without a penalty, however, the optimizer has no incentive to reach a density of 0 or 1 [39–44] or to form discrete fibers. Discrete designs are therefore obtained through the projection described in the next section.

### *2.4. Projection of density and fiber*

For the linear material model, the floating projection topology optimization (FPTO) method [40,41,45] drives the density to 0 or 1 with a smoothed Heaviside function instead of a penalized stiffness. We follow this approach for the density and extend it to the fiber. To remove the dependence on the mesh [46], the design variables are first filtered as

$$\begin{cases} \tilde{x}_e = \dfrac{\sum_{i \in N_e} \omega_{ei}\, x_i}{\sum_{i \in N_e} \omega_{ei}} \\ \omega_{ei} = \max(0,\, r_{\min} - r_{ei}) \end{cases} \tag{15}$$

where $r_{\min}$ is the filter radius, $r_{ei}$ the distance between the centers of elements $e$ and $i$, and $N_e$ the set of elements with $r_{ei} < r_{\min}$. The filter blurs the edges of the matrix. The filtered density $\tilde{x}_e$ is therefore projected to the physical density $\hat{x}_e$ [36,47] as

$$\hat{x}_e = \frac{\tanh(\beta_x\, \eta) + \tanh[\beta_x(\tilde{x}_e - \eta)]}{\tanh(\beta_x\, \eta) + \tanh[\beta_x(1 - \eta)]} \tag{16}$$

where $\beta_x$ is the sharpness and $\eta = 0.5$ the threshold (Fig. **5**(a)). A larger $\beta_x$ pushes the design variables more strongly toward 0 or 1. As in FPTO, every iteration also projects the design variables themselves, with a floating threshold that preserves their volume (Section 3.4). The next iteration thus starts from a design that is already more discrete, which drives the density to 0 or 1.

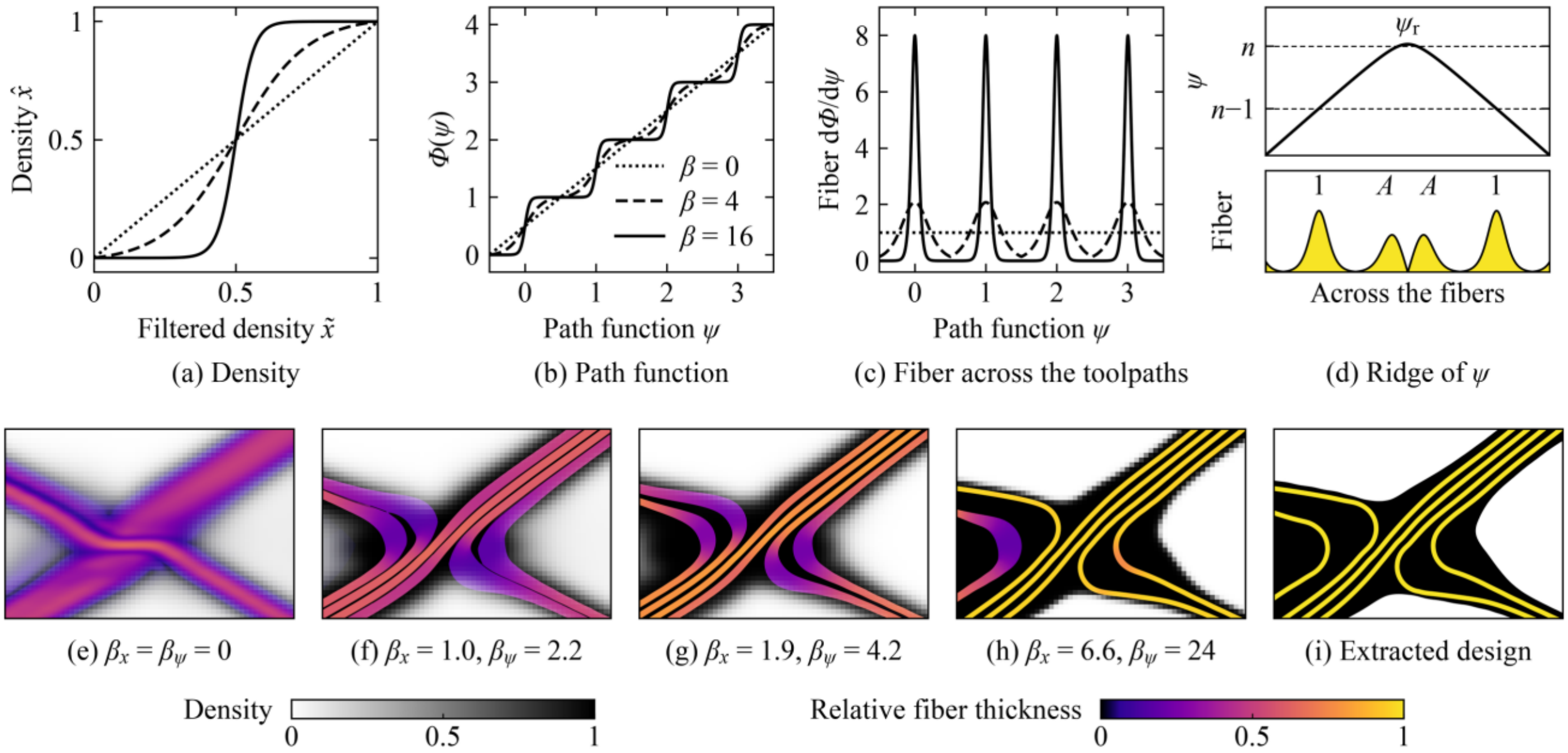

**Fig. 5.** One projection for both fields. (a) Density, Eq. (16). (b) Path function, Eq. (17). (c) Fiber across the toolpaths, the derivative of (b). (d) Partly formed fibers on both sides of a ridge of $\psi$ (upper curve), between two complete ones. Lower curve: material across the fibers. (e)–(i) Joint of the diagonals in the double-clamped beam at the end of levels 0, 2, 5, and 11, and the extracted design. In (e) the fiber is smeared. In (f)–(h) every fiber is drawn as a ribbon of constant cross-section.

A fiber exists where $\psi$ passes an integer. The same projection is therefore applied to the path function and repeated around every integer $n$ (Fig. **5**(b)) as

$$\begin{cases} \Phi(\psi) = n + \dfrac{\tanh(0.5\,\beta_\psi) + \tanh[\beta_\psi(\psi - n)]}{2\tanh(0.5\,\beta_\psi)} \\ n = \mathrm{round}(\psi) \end{cases} \tag{17}$$

with its own sharpness $\beta_\psi$. $\Phi$ is a smoothed staircase with one step at every toolpath, so it changes by one whenever a toolpath is crossed. Its derivative shows how the material of the fibers is distributed across the toolpaths (Fig. **5**(c)). The derivative and its integral over one step are

$$\begin{cases} \dfrac{\mathrm{d}\Phi}{\mathrm{d}\psi} = \dfrac{\beta_\psi\,\{1 - \tanh^2[\beta_\psi(\psi - n)]\}}{2\tanh(0.5\,\beta_\psi)} \\ \displaystyle\int_{n-0.5}^{n+0.5} \dfrac{\mathrm{d}\Phi}{\mathrm{d}\psi}\,\mathrm{d}\psi = 1 \end{cases} \tag{18}$$

With a small $\beta_\psi$, the fiber is smeared over the entire distance to its neighbors. A larger $\beta_\psi$ gathers its material around the contour, until one discrete fiber lies on every contour $\mathcal{T}_n$ (Fig. **5**(e)–(i)). The integral always equals 1. One contour therefore carries the material of exactly one fiber at every sharpness, whether it runs beside others or alone. This differs from fibers that are defined as the region where a periodic function of $\psi$ exceeds a threshold [9], because the width of such fibers grows with their distance $s$.

The relaxation gives the optimizer freedom while topology and toolpaths form. With smeared fiber, the compliance responds to $\psi$ almost everywhere in the structure. With discrete fibers it would respond only near the toolpaths, because $\mathrm{d}\Phi/\mathrm{d}\psi$ vanishes between them (Fig. **5**(c)). The optimization can therefore depart from the initial toolpaths and reconnect entire groups of fibers (Section 3.1). A smeared fiber has the same volume as a discrete one and, on average, the same spacing, so both can be constrained before the fibers are discrete.

The projection also allows fibers to appear, fade, and reconnect. Where $\psi$ has a ridge whose height $\psi_{\mathrm{r}}$ is close to an integer $n$ ($n - 0.5 < \psi_{\mathrm{r}} < n + 0.5$), each side of it carries a fiber that is only partly formed (Fig. **5**(d)). Its cross-section, relative to a complete one, is

$$A = \int_{n-0.5}^{\psi_{\mathrm{r}}} \frac{\mathrm{d}\Phi}{\mathrm{d}\psi}\, \mathrm{d}\psi = \Phi(\psi_{\mathrm{r}}) - n \tag{19}$$

It grows smoothly from 0 to 1 as $\psi_{\mathrm{r}}$ passes the integer. With increasing sharpness, a fiber with $A$ below 0.5 fades, and one above 0.5 is completed, just as an element with a filtered density below or above 0.5 becomes void or solid. At a saddle of $\psi$, two fibers exchange their connections in the same gradual manner. The number of fibers, their routes, and their connections are therefore results of the optimization.

### *2.5. Counting the fibers*

Stiffness, fiber budget, and spacing all depend on the local amount of fiber. If this amount were evaluated differently for each of them, the optimizer could gain stiffness from fiber that is not counted in the constraints. We therefore derive all three from one count, the coverage $\chi$, so that a fiber that stiffens the structure also consumes the fiber budget and occupies space. The coverage of a point $\mathbf{x}$ is half the number of times that a circle of diameter $h$ around it meets the center lines (Fig. **1**(b) and (c)). It is 1 within $h/2$ of a single center line, 0 farther away, and 2 where two fibers, or the two arms of one that turns back, are closer than $h$. The projected path function extends this count to fibers that are still forming. Each time the circle meets a fiber, $\Phi$ changes by the relative cross-section $A$ of this fiber. Half the sum of these changes is the coverage, computed as

$$\chi(\mathbf{x}) = \frac{1}{2} \sum_{i=1}^{16} |\Phi(\psi(\mathbf{y}_{i+1})) - \Phi(\psi(\mathbf{y}_i))| \tag{20}$$

where $\mathbf{y}_i$ are 16 points on the circle and $\mathbf{y}_{17} = \mathbf{y}_1$. This number is sufficient, because the polygon through these points deviates from the circle by at most $0.01h$, and neighboring points are only $0.2h$ apart, so that the two arms of a turn are counted separately down to this distance. For straight fibers, the coverage computed in this way differs by less than 1% on average from that with 512 points.

A circle is used because it counts both arms of a fiber that turns back. The distance $s$ of Eq. (3) would not reveal that these arms are too close, because it becomes infinite at the ridge of $\psi$ between them.

The coverage also yields the fiber volume. A discrete fiber has the coverage 1 within $h/2$ of its center line, so its coverage integrates to $h$ times its length. By Poincaré’s formula [48], this holds for fibers of any shape and at every sharpness, so that

$$\sum_{e=1}^{N} \chi_e V_e = \int_{\Omega} \chi \,\mathrm{d}\Omega = h \int_{\Omega} \frac{\mathrm{d}\Phi}{\mathrm{d}\psi}\, |\nabla\psi| \,\mathrm{d}\Omega = h\,L \tag{21}$$

with the element volume $V_e$ and the total fiber length $L$. Fibers that are partly formed count in proportion to their cross-sections. The fiber volume in Eq. (1) is thus the volume $wL$ of the fibers themselves, relative to that of the domain.

Because every fiber represents its entire lane, the orientation angle $\theta_e$ of an element is the mean direction of the fibers in it and around it, up to the distance $h$.

### *2.6. Manufacturing constraints*

The fiber budget is constrained directly by the sum of the coverage in Eq. (1). This section derives the other two constraints, on the spacing and on the turning radius.

The spacing is controlled through the coverage as well. By Eq. (21), parallel toolpaths at a distance $s$ have the mean coverage $h/s$, so $s \geq h$ means that the mean coverage is at most 1. Near edges and voids there is less space, because a fiber must not leave the matrix. The mean coverage around every element must therefore not exceed the available space, which is written as

$$\begin{cases} g_{\mathrm{s},e} = \dfrac{\sum_i \omega_{ei}^h \left[\chi_i - \min(1, 2\hat{x}_i)\right]}{\sum_i \omega_{ei}^h} \leq 0 \\ \omega_{ei}^h = \max\left(0, 1 - \dfrac{|\Delta x_{ei}|}{h}\right) \max\left(0, 1 - \dfrac{|\Delta y_{ei}|}{h}\right) \end{cases} \tag{22}$$

where the weight $\omega_{ei}^h$ falls to zero at the distance $h$, with the horizontal and vertical distances $\Delta x_{ei}$ and $\Delta y_{ei}$ between the centers of elements $e$ and $i$. Where the density is 1, there is space for one fiber per lane. In the final design, the edge of the matrix lies near $\hat{x} = 0.5$, so the space shrinks to zero below this value. One inequality thus keeps the fibers apart and inside the matrix, while voids are free to open, move, and close. One row of elements outside the free edges of the domain, where $\hat{x}$ is 0 and $\psi$ keeps its edge value, is included with the weight $\tanh(\beta_\psi/2)$. At the end of the optimization, the entire lane of every fiber therefore lies inside the domain.

A fiber that is only partly formed needs less space. With the relative cross-section $A_i$ it occupies the width $A_i h$, and fibers that lie side by side are $(A_i + A_j)\, h/2$ apart on average (Fig. **1**(d)). A new fiber can therefore grow between two others, which move apart as it grows.

If every point had its own constraint on the turning radius, the optimizer could move a sharp turn to a point where the penalty is still small. Instead, a single quantity measures all turns that are too sharp. An arc of angle $\alpha$ and radius $r$ has the length $r\alpha$, but at the minimum radius it would have the length $R\alpha$ (Fig. **1**(e)). Because $|\kappa| = 1/r$ on the arc, the missing length is an integral over the length $\ell$ along the fiber, written as

$$(R - r)\,\alpha = \int \max(0, R\,|\kappa| - 1)\,\mathrm{d}\ell \tag{23}$$

Eq. (21) holds for a circle of any diameter. With the diameter $w$, it turns the sum over all fibers into a sum over all elements. The missing length, relative to the length that the fiber budget allows, has to vanish, so the constraint is

$$g_\kappa = \frac{1 - q}{V_\mathrm{f}\, V_0} \frac{1}{N} \sum_{e=1}^{N} \chi_{w,e} \max(0, R\,|\kappa_e| - 1) - \varepsilon_\kappa \leq 0 \tag{24}$$

where $\chi_{w,e}$ is the mean of $\chi_w$ over the element, and $\chi_w$ is the coverage on a circle of diameter $w$. It is zero beside the fibers, so only points on a fiber contribute. The sum itself cannot become negative, so a tolerance of $\varepsilon_\kappa = 0.1\%$ is allowed. The curvature of an element is

$$\kappa_e = \frac{\int_{\Omega_e} \chi_w\, \kappa\, \mathrm{d}\Omega}{\int_{\Omega_e} \chi_w\, \mathrm{d}\Omega} \tag{25}$$

which is the average over the piece of fiber in the element, so that no kink between the element centers is missed. The factor $1 - q$, with the non-discreteness $q$ of Section 3.3, phases the constraint in as the fibers become discrete, because smeared fiber has no turns.

## 3. Optimization and extraction

This section introduces the algorithm. It starts from toolpaths along the principal stress directions (Section 3.1). The compliance and the manufacturing constraints are combined in one loss function (Section 3.2). A continuation makes matrix and fibers discrete at the same pace (Section 3.3), and both are updated in one loop (Section 3.4) with the sensitivities of Section 3.5. After every level, a design is extracted and compared with the optimization model, and this comparison determines when the optimization terminates (Section 3.6).

### *3.1. Initial toolpaths from the flow field*

The toolpath problem is not convex, so the optimization should ideally start from toolpaths that already follow the forces. Such toolpaths are derived from the optimal fiber field at uniform density, in which every element has its own coverage $\chi_e$ and orientation angle $\theta_e$. The coverage follows from an optimality criterion of the form of Eq. (35) for the prescribed fiber volume, and the angle, between −90° and 90°, from the principal stress of larger magnitude. As in [20], coverage and angle define the velocity of a fiber flow, here with the sign of the stress $\sigma_e$ along the fiber, as

$$\mathbf{v}_e = (v_e^x,\, v_e^y)^{\mathsf{T}} = \operatorname{sgn}(\sigma_e)\, \frac{\chi_e}{h}\, (\cos\theta_e,\, \sin\theta_e)^{\mathsf{T}} \tag{26}$$

Tension flows to the right and compression to the left, so that one can turn into the other (Fig. **6**(a)). The initial path function $\psi_0$ is the stream function of this flow, $\mathbf{v} = (\partial\psi/\partial y, -\partial\psi/\partial x)^{\mathsf{T}}$, because the contours of a stream function are streamlines. It is fitted by least squares to the velocities of all elements, collected in $\mathbf{v}_0$, as

$$\boldsymbol{\psi}_0 = \underset{\boldsymbol{\psi}}{\operatorname{argmin}} \left( \frac{1}{2} \|\mathbf{A}\,\boldsymbol{\psi} - \mathbf{v}_0\|^2 + \frac{1}{2} \|\mathbf{L}\,\boldsymbol{\psi}\|^2 \right) \tag{27}$$

where $\boldsymbol{\psi}$ is the vector of the nodal values of $\psi$, $\mathbf{A}$ the matrix of the differential operator $(\partial/\partial y, -\partial/\partial x)^{\mathsf{T}}$, and $\mathbf{L} = h\,\mathbf{A}^{\mathsf{T}}\mathbf{A}$ that of the curl times $h$, which keeps $\psi_0$ smooth. After scaling to the prescribed fiber volume, the contours lie closer together where more fiber is needed (Fig. **6**(b)). The network and the constants $c_i$, which start from the values of $\psi_0$ on the edges, are then fitted to $\psi_0$ and to its gradient in 1500 steps. The gradient sets the directions and distances of the fibers. The first layer of the network starts with random positions, directions, and widths between $3h$ and $15h$, so that it can form turns everywhere. The optimization can still reconnect the fibers. For example, the fibers through the middle of Fig. **6**(b) run from the upper left to the lower right at the start and from the lower left to the upper right in the final design (Fig. **2**(a)).

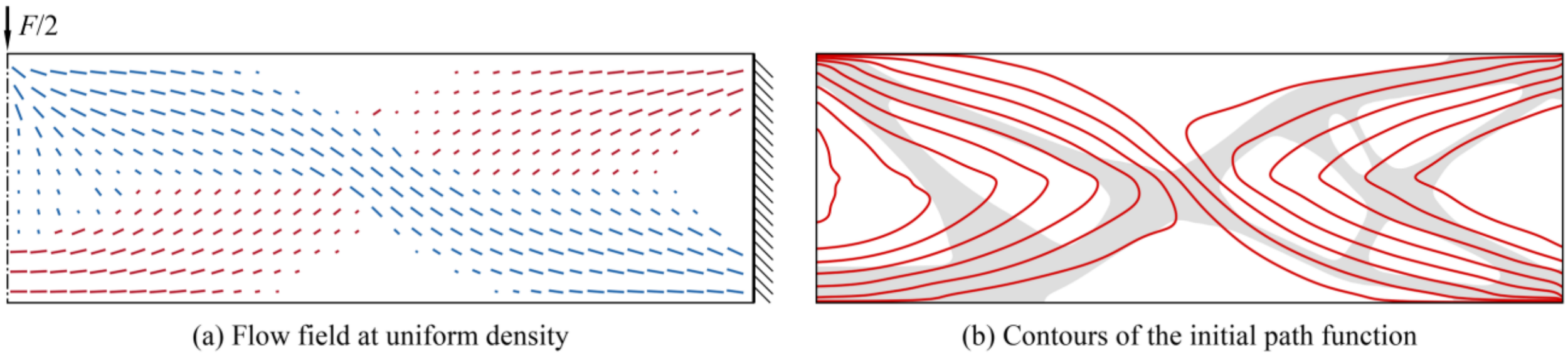

**Fig. 6.** Initial path function of the double-clamped beam (right half). (a) Optimal fiber field at uniform density, read as a flow. The length of the lines shows the amount. Red: tension, blue: compression. (b) Contours of the path function that follows this flow. Gray: the final design.

### *3.2. Loss function*

A network is trained by minimizing one scalar, whereas Eq. (1) has several constraints. We therefore define a loss function that adds to the compliance one penalty term for each constraint on the toolpaths. We use the form of an augmented Lagrangian [49], because it meets the constraints without very large penalties. The loss function is

$$\mathcal{L}(x_e, \Theta, c_i) = \underbrace{\frac{C}{C_0}}_{\text{compliance}} + \underbrace{\frac{1}{V_0 N} \sum_e P_\mu(g_{\mathrm{s},e}; \lambda_{\mathrm{s},e})}_{\text{spacing}} + \underbrace{P_{\mu_\kappa}(g_\kappa; \lambda_\kappa)}_{\text{turning}} + \underbrace{P_\mu(g_\mathrm{f}; \lambda_\mathrm{f})}_{\text{fiber budget}} \tag{28}$$

with the penalty function

$$P_\mu(g; \lambda) = \frac{\max(0,\, \lambda + \mu\, g)^2 - \lambda^2}{2\,\mu} \tag{29}$$

for a constraint $g \le 0$ with the multiplier $\lambda$ and the penalty parameter $\mu$ ($\mu_\kappa$ for the turning). $P_\mu$ is constant where the constraint is met with a sufficient margin and rises where it is violated. The first term of Eq. (28) is the compliance relative to $C_0$, that of the optimal fiber field (Section 3.1). The second controls the spacing by Eq. (22). Every element has its own multiplier, and $V_0 N$ is the number of elements that the structure fills. The third limits the turning by Eq. (24), and the fourth the fiber budget, where $g_\mathrm{f}$ is the fiber volume in Eq. (1) divided by its limit, minus 1.

The multipliers $\lambda$ balance the terms against each other and are updated during the optimization. All except $\lambda_\mathrm{f}$ start at 0. Each multiplier increases while its constraint is violated and decreases while it is satisfied, according to

$$\lambda^{\text{new}} = \max(0,\, \lambda + \tau\, \mu\, g) \tag{30}$$

with the rate $\tau$. While the fiber is still smeared, $\psi$ is simply scaled to the prescribed fiber volume. From $\beta_\psi = 3$ on (Section 3.3), scaling would shift the fibers that have formed, so the fiber budget term is used instead, starting with $\lambda_\mathrm{f} = 0.8$. An additional term of the same form keeps every edge constant $c_i$ at least 0.15 away from the nearest integer, because for an integer $c_i$ the free edge $\Gamma_i$ itself would be a toolpath.

The density is optimized with the same loss function, in which only the compliance and the spacing term depend on the density. The limit $V_0$ on the volume of the structure is left to the optimizer of the density (Section 3.4).

### *3.3. Concurrent continuation*

Matrix and fibers have to become discrete at the same pace. If the matrix were fixed first, the fibers would have to follow it. If the fibers were fixed first, their number and routes could no longer adapt to the matrix. The difficulty is to compare the two fields. The sharpness $\beta$ of a projection is usually raised in prescribed steps [36], with the progress of the objective or of the share of intermediate densities [50,51], or by an outer optimization [52]. Where two fields are projected, both follow one schedule [28], or each has its own [29,53]. However, the same $\beta$ does not correspond to the same degree of discreteness in both fields. For the matrix, the width of an edge with intermediate densities depends on the filter radius as well. The width of a smeared fiber depends on the distance to the next one, which is small where fibers lie close together and large where a fiber runs alone.

We therefore prescribe how far each field still is from its discrete design, and let the sharpness follow. For a density, this distance is commonly measured by the mean of $4\hat{x}_e(1 - \hat{x}_e)$ [54]. A measure of this kind has also been constrained directly to reach a 0/1 design [39]. Here, a measure is needed that is comparable for density and fiber. For this purpose, we use the share $S$ of the material that already lies within the discrete design.

For the density, the discrete design is the 0/1 design of the same volume, that is, the set $\Omega^*$ of the densest elements. For the fiber, it consists of strips of width $w$ along the contours. The two shares are

$$\begin{cases} S_x = \dfrac{\sum_{e \in \Omega^*} \hat{x}_e}{\sum_{e=1}^{N} \hat{x}_e} \\ S_\psi = \dfrac{\sum_{e=1}^{N} \hat{x}_e \, |\nabla\psi|_e \, S_e}{\sum_{e=1}^{N} \hat{x}_e \, |\nabla\psi|_e} \end{cases} \tag{31}$$

where $\Omega^*$ contains $\sum_e \hat{x}_e$ elements. $S_e$ is the share of one fiber that lies within its strip. With the distance $s_e = 1/|\nabla\psi|_e$ between the fibers at the element and Eq. (18), it is

$$S_e = \int_{n-w/(2s_e)}^{n+w/(2s_e)} \frac{\mathrm{d}\Phi}{\mathrm{d}\psi} \, \mathrm{d}\psi = \frac{\tanh[\beta_\psi \, w/(2s_e)]}{\tanh(0.5 \, \beta_\psi)} \tag{32}$$

which is also the relative thickness that the figures show in color. The mean over all fibers is weighted with their amount $\hat{x}_e|\nabla\psi|_e$.

Because the two shares start and end at different values, both are normalized to the same range. This gives the non-discreteness, defined as

$$q = \frac{S^{\text{max}} - S}{S^{\text{max}} - S^{\text{rel}}} \tag{33}$$

where $S^{\text{rel}}$ is the share in the relaxed design and $S^{\text{max}}$ that of the sharpest design that the mesh can represent. In this design, the edge of the matrix is one element wide, and the edge of a fiber is as wide as two of the intervals $h/8$ at which the coverage is computed. $q$ is 1 for the relaxed design and 0 for a design that is as discrete as possible (Fig. **7**). In the relaxed double-clamped beam, for example, 84% of the matrix and 41% of the fiber are already in place, but both fields have $q$ = 100%.

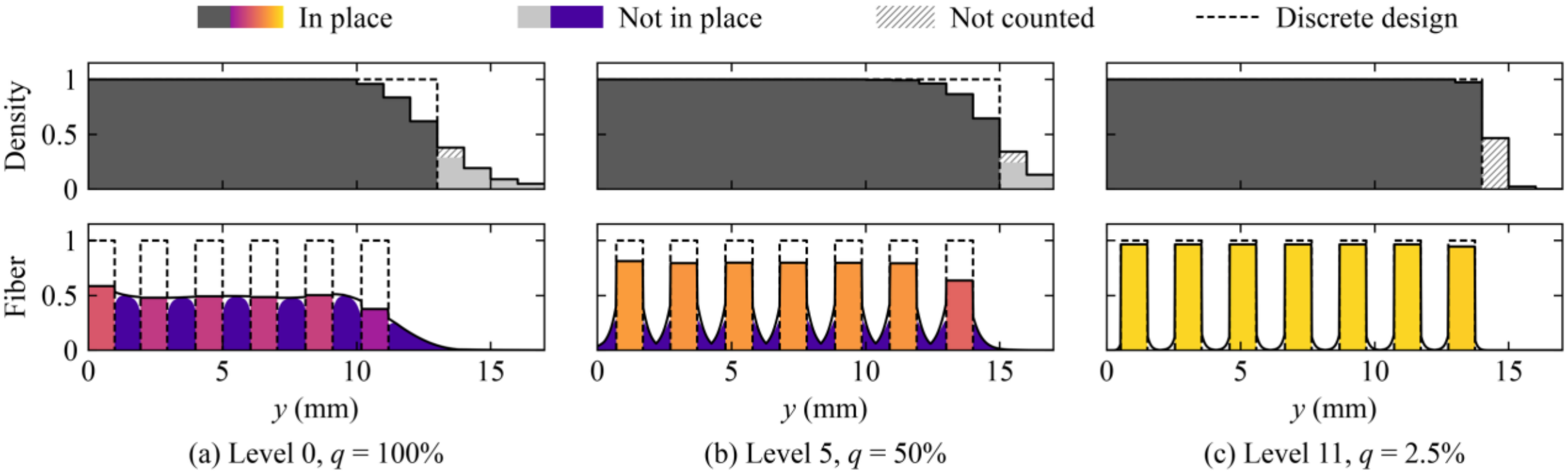

**Fig. 7.** Non-discreteness on a section through the lower chord of the double-clamped beam at three levels. Upper row: density. Lower row: relative fiber thickness, averaged over each strip, which also gives the color. Dashed lines: the discrete design to which the two fields would be converted at this level. $q$ is the amount that is not in place, relative to the relaxed design. It is measured over the whole structure. Hatched: what lies outside even at $q = 0$, because of the mesh. It is not counted.

The optimization then runs through a sequence of levels $k$, each with one prescribed value $q_k$ for both fields. With $q_x$ and $q_\psi$ denoting the values of Eq. (33) for the density and for the fiber, this condition reads

$$\begin{cases} q_x(\beta_x) = q_\psi(\beta_\psi) = q_k \\ q_0 = 1 \\ q_{k+1} = q_k - \min\left(0.1, \dfrac{q_k}{2}\right) \end{cases} \tag{34}$$

that is, 100, 90, …, 10, 5, 2.5%, and so on until the optimization terminates. Level 0 is the relaxed problem without projection ($\beta_x \to 0$ and $\beta_\psi \to 0$). At every level, density and toolpaths are optimized with the $q_k$ of that level until the compliance no longer changes (Section 3.4). Toward the end, the steps become smaller, so that the last, isolated fibers are completed gradually. Eq. (34) has one unknown per field, and $q$ decreases with increasing $\beta$. The equation is therefore solved by bisection, just as the threshold of a volume-preserving projection is found from the volume [55]. Both values of $\beta$ follow the design from iteration to iteration. At every level, matrix and fibers are thus equally far from their discrete designs, and the optimization remains concurrent until the end.

### *3.4. Optimization loop*

Density and toolpaths are updated in one loop (Fig. **8**), with the same finite element analyses. At the beginning, the network is trained for 600 steps at uniform density, so that the toolpaths settle before the topology starts to form. After that, one iteration consists of 100 steps of the path function and one update of the density, so that the toolpaths can follow every change of the matrix. The network is trained with AMSGrad [56], a variant of Adam, in many small steps because the toolpath problem is not convex. Each step requires one finite element analysis, which gives both the loss and its gradient (Section 3.5), and is followed by an update of the multipliers.

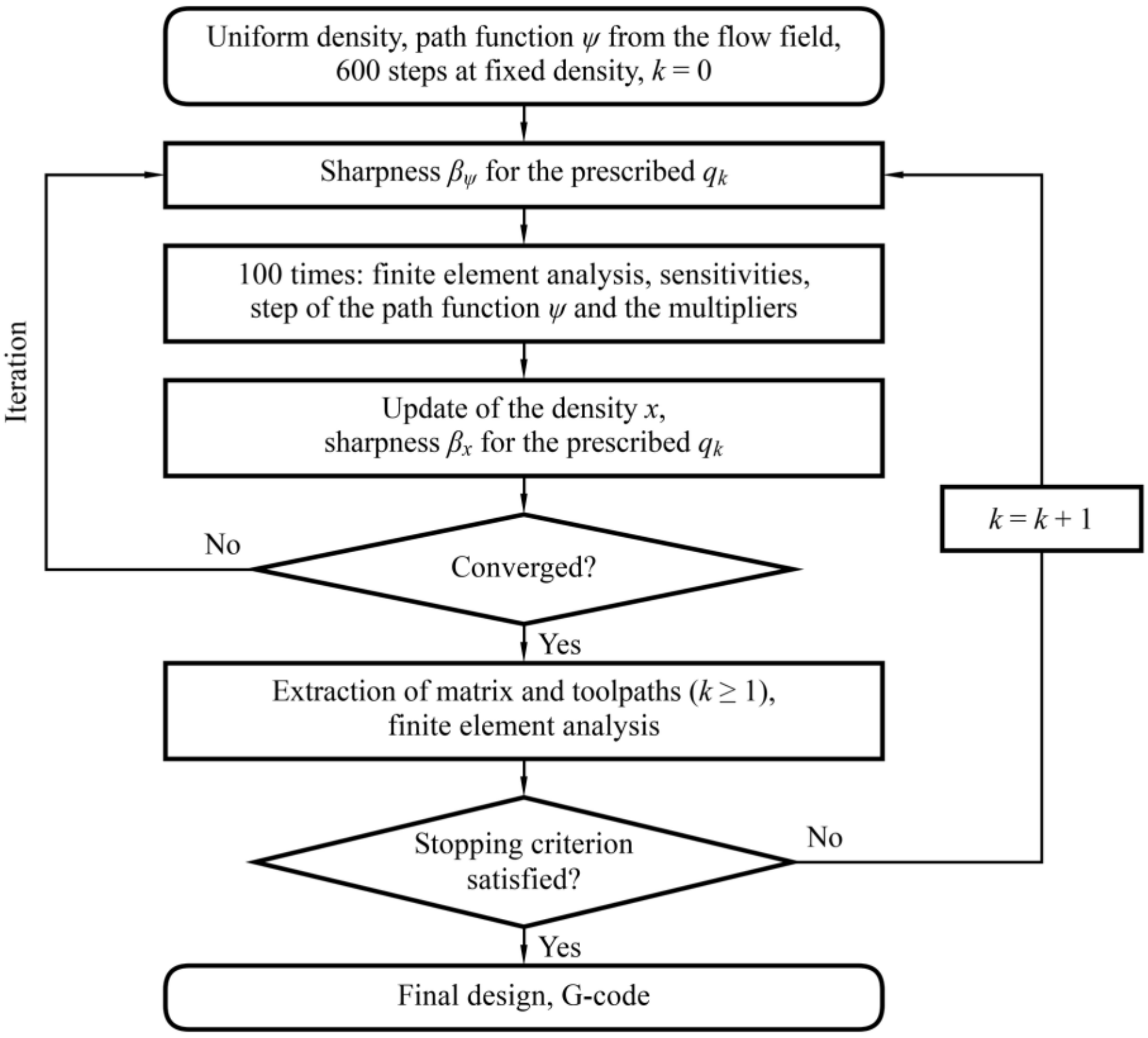

**Fig. 8.** Flow chart of the algorithm. Left loop: iterations of one level. Right loop: levels $k$ with the prescribed non-discreteness $q_k$.

The density is then updated once, with its sensitivities averaged over about the last 50 of these steps to smooth out small fluctuations of the toolpaths. Because the relaxed density problem is convex for fixed toolpaths and requires only a few steps, one step of the classical optimizer CONLIN [32] is taken per iteration. It updates the design variables of iteration $m$ to

$$\begin{cases} \bar{x}_e = \min\left[1, x_e^{(m)} \left(\dfrac{\max(0, -\partial \mathcal{L} / \partial x_e)}{\Lambda \, \partial V / \partial x_e}\right)^{1/2}\right] \\ V = \dfrac{1}{N} \displaystyle\sum_{e=1}^{N} \hat{x}_e \end{cases} \tag{35}$$

where the multiplier $\Lambda$ is found from $V = V_0$, linearized in $x_e$. Eq. (15), applied to $\bar{x}_e$, gives $\tilde{x}_e$, and Eq. (16) the new physical density. The floating projection of the FPTO method [40,41,45] then provides the next design variables $x_e^{(m+1)}$. It is Eq. (16) with a floating threshold $\eta^*$ in place of $\eta$, set so that the volume of the design variables stays that of $\bar{x}_e$.

To keep the changes small, neither $\hat{x}_e$ nor $x_e$ changes by more than 0.02 in one iteration. Eq. (34) is solved for $\beta_x$ after every filtering and for $\beta_\psi$ before every iteration. A level takes at least 30 iterations, which give both fields time to adapt, and at most 100. It ends when the compliances $C^{(m)}$ of the last ten iterations satisfy [57]

$$\frac{\left|\sum_{i=1}^{5} (C^{(m-i+1)} - C^{(m-i-4)})\right|}{\sum_{i=1}^{5} C^{(m-i+1)}} \leq 0.1\% \tag{36}$$

The next level starts from the design obtained in this way.

### *3.5. Sensitivity analysis*

One finite element analysis gives the sensitivities with respect to all design variables, because the compliance is self-adjoint. In our program, the finite element analysis, Eq. (40), and Eq. (45) are coded directly, and the rest of the chain is evaluated by automatic differentiation with the Python library JAX [58]. The main sensitivities are written out here to show how density and toolpaths affect the loss. The penalty function has the derivative $\partial P_\mu / \partial g = \max(0, \lambda + \mu\, g)$. With respect to the physical density, the compliance and the spacing contribute as

$$\frac{\partial \mathcal{L}}{\partial \hat{x}_e} = \frac{1}{C_0} \frac{\partial C}{\partial \hat{x}_e} + \frac{1}{V_0 N} \sum_i \max(0, \lambda_{\mathrm{s},i} + \mu\, g_{\mathrm{s},i}) \frac{\partial g_{\mathrm{s},i}}{\partial \hat{x}_e} \tag{37}$$

where the sensitivity of the compliance at fixed $f_e$, with the displacement vector $\mathbf{U}_e$ of the element, is

$$\frac{\partial C}{\partial \hat{x}_e} = -\mathbf{U}_e^{\mathsf{T}} \frac{\partial \mathbf{K}_e}{\partial \hat{x}_e} \mathbf{U}_e = -\mathbf{U}_e^{\mathsf{T}} \left( \int_{\Omega_e} \mathbf{B}^{\mathsf{T}}\, \mathbf{T}^{\mathsf{T}}\, \mathbf{D}^0\, \mathbf{T}\, \mathbf{B}\, \mathrm{d}\Omega \right) \mathbf{U}_e \tag{38}$$

and that of the spacing, by Eq. (22), is

$$\frac{\partial g_{\mathrm{s},i}}{\partial \hat{x}_e} = \begin{cases} -2\, \omega_{ie}^h / \sum\limits_j \omega_{ij}^h, & \hat{x}_e < 0.5 \\ 0, & \text{otherwise} \end{cases} \tag{39}$$

Where toolpaths lack space, this term raises the density, so the matrix grows where the fibers need it. The chain rule over projection and filter gives the derivatives with respect to the design variables as

$$\begin{cases} \dfrac{\partial \mathcal{L}}{\partial x_i} = \sum\limits_{e \in N_i} \dfrac{\partial \mathcal{L}}{\partial \hat{x}_e} \dfrac{\partial \hat{x}_e}{\partial \tilde{x}_e} \dfrac{\partial \tilde{x}_e}{\partial x_i} \\ \dfrac{\partial \hat{x}_e}{\partial \tilde{x}_e} = \dfrac{\beta_x \{1 - \tanh^2[\beta_x(\tilde{x}_e - 0.5)]\}}{2\tanh(0.5\, \beta_x)} \\ \dfrac{\partial \tilde{x}_e}{\partial x_i} = \dfrac{\omega_{ei}}{\sum_{j \in N_e} \omega_{ej}} \end{cases} \tag{40}$$

The network is trained with the gradient

$$\begin{aligned} \frac{\partial \mathcal{L}}{\partial \Theta} = {} & \frac{1}{C_0} \frac{\partial C}{\partial \Theta} + \frac{1}{V_0 N} \sum_e \max(0, \lambda_{\mathrm{s},e} + \mu\, g_{\mathrm{s},e}) \frac{\partial g_{\mathrm{s},e}}{\partial \Theta} \\ & + \max(0, \lambda_\kappa + \mu_\kappa\, g_\kappa) \frac{\partial g_\kappa}{\partial \Theta} + \max(0, \lambda_{\mathrm{f}} + \mu\, g_{\mathrm{f}}) \frac{\partial g_{\mathrm{f}}}{\partial \Theta} \end{aligned} \tag{41}$$

and the edge constants $c_i$ with the analogous one. The compliance depends on the toolpaths through the fiber content and the orientation angle of the elements as

$$\frac{\partial C}{\partial \Theta} = \sum_{e=1}^{N} \left( \frac{\partial C}{\partial f_e} \frac{\partial f_e}{\partial \Theta} + \frac{\partial C}{\partial \theta_e} \frac{\partial \theta_e}{\partial \Theta} \right) \tag{42}$$

with

$$\begin{cases} \dfrac{\partial C}{\partial f_e} = -\hat{x}_e\, \mathbf{U}_e^{\mathsf{T}} \left( \displaystyle\int_{\Omega_e} \mathbf{B}^{\mathsf{T}}\, \mathbf{T}^{\mathsf{T}}\, \dfrac{\partial \mathbf{D}^0}{\partial f_e}\, \mathbf{T}\, \mathbf{B}\, \mathrm{d}\Omega \right) \mathbf{U}_e \\ \dfrac{\partial C}{\partial \theta_e} = -2\, \hat{x}_e\, \mathbf{U}_e^{\mathsf{T}} \left( \displaystyle\int_{\Omega_e} \mathbf{B}^{\mathsf{T}}\, \mathbf{T}^{\mathsf{T}}\, \mathbf{D}^0\, \dfrac{\partial \mathbf{T}}{\partial \theta_e}\, \mathbf{B}\, \mathrm{d}\Omega \right) \mathbf{U}_e \end{cases} \tag{43}$$

where

$$\frac{\partial \mathbf{T}}{\partial \theta_e} = \begin{bmatrix} -\sin 2\theta_e & \sin 2\theta_e & \cos 2\theta_e \\ \sin 2\theta_e & -\sin 2\theta_e & -\cos 2\theta_e \\ -2\cos 2\theta_e & 2\cos 2\theta_e & -2\sin 2\theta_e \end{bmatrix} \tag{44}$$

The fiber content follows from the coverage. The sum in Eq. (20) is twice the sum of the maxima of $\Phi$ along the circle minus twice the sum of its minima, and only these points contribute. For a given sharpness, this gives

$$\frac{\partial \chi}{\partial \psi(\mathbf{y}_i)} = \begin{cases} \mathrm{d}\Phi/\mathrm{d}\psi, & \text{if } \Phi \text{ has a maximum at } \mathbf{y}_i \\ -\mathrm{d}\Phi/\mathrm{d}\psi, & \text{if } \Phi \text{ has a minimum at } \mathbf{y}_i \\ 0, & \text{otherwise} \end{cases} \tag{45}$$

The orientation angle of Eq. (3) depends on the gradient of $\psi$ as

$$\begin{cases} \dfrac{\partial \theta}{\partial \psi_x} = -\dfrac{\psi_y}{\psi_x^2 + \psi_y^2} \\ \dfrac{\partial \theta}{\partial \psi_y} = \dfrac{\psi_x}{\psi_x^2 + \psi_y^2} \end{cases} \tag{46}$$

and $\psi$ itself on the edge constants and on the parameters of the network as

$$\begin{cases} \dfrac{\partial \psi}{\partial c_i} = \gamma_i \\ \dfrac{\partial \psi}{\partial \Theta} = d(\mathbf{x}) \displaystyle\sum_j B_j(\mathbf{x})\, \dfrac{\partial\, \mathrm{NN}(\mathbf{x}_j; \Theta)}{\partial \Theta} \end{cases} \tag{47}$$

where the last factor is found by backpropagation. The constraints depend on the toolpaths through the coverage and, for the turning radius, also through the curvature.

### *3.6. Extraction and stopping criterion*

The optimized fields still have to become toolpaths that a printer can follow. At the end of every level from level 1 on, the design is extracted as it would be printed (Fig. **8**, lower part). The density is converted to a 0/1 design of the prescribed volume, and the integer contours become toolpaths. Each toolpath follows its contour and deviates from it only where the contour turns too sharply, comes too close to another one, or leaves the matrix (Appendix A). Only minor corrections remain in this step, because the constraints have already been enforced during the optimization. In the final designs of Section 4, every contour becomes one toolpath, and no point moves by more than 0.7 mm.

At every level, the extracted design is compared with the optimization model, that is, with the projected fields before the extraction, as in [41]. The extracted design is analyzed with the material model of Section 2.3, where $\hat{x}$ is the 0/1 design and $\chi$ is 1 in the lanes along the toolpaths and 0 beside them. The optimization terminates at the first level $k$ at which this design satisfies all constraints and

$$
\begin{cases}
q_k \leq 10\% \\
\left| \dfrac{C_k^{\text{ext}}}{C_k} - 1 \right| \leq 1\% \\
\left| \dfrac{C_k^{\text{ext}}}{C_j^{\text{ext}}} - 1 \right| \leq 0.5\%
\end{cases}
\tag{48}
$$

where $C_k^{\text{ext}}$ is the compliance of the extracted design, $C_k$ that of the optimization model, and $j$ the last level before $k$ with a feasible design. All compliances are converted to the prescribed fiber volume before they are compared, because the extracted design can contain slightly less fiber. The three conditions mean that the fibers, like the matrix, are nearly discrete, that the optimization model agrees with the extracted design, and that the compliance of the extracted design has converged. The design of this level is the final design.

## 4. Numerical examples

This section presents three examples. The double-clamped beam (Section 4.1) shows how the fibers form during the optimization and how the inputs control the design. The MBB beam (Section 4.2) compares concurrent with sequential optimization and varies the minimum spacing. The L-bracket (Section 4.3) compares the optimized toolpaths with standard infill patterns and converts the design to G-code for a printer.

The fibers are $w = 1$ mm wide, their center lines are at least $h = 2$ mm apart, and, as in [19], they turn with a radius of at least $R = 5$ mm (Fig. **1**(a)). The material constants are $E_{\text{f1}} = 69.4$ GPa, $E_{\text{f2}} = 5.5$ GPa, $G_{\text{f12}} = 1.9$ GPa, and $\nu_{\text{f12}} = 0.33$ for the fiber and $E_{\text{m}} = 4.76$ GPa and $\nu_{\text{m}} = 0.37$ for the matrix [21]. The optimization uses square elements of size $a = 1$ mm, with a residual density of $10^{-6}$ in the voids. The compliance $C$ of an extracted design is given for elements of 0.5 mm, a thickness of 1 mm, and one half of each symmetric beam.

All thirteen concurrent designs (nine of the double-clamped beam, three of the MBB beam, one of the L-bracket) were obtained with the same settings of the algorithm and pass the check of Appendix A. The step size of the path function is 0.001 for the parameters $\Theta$ and 0.002 for the constants $c_i$, with the norm of the gradient limited to 0.01. The penalty parameters are $\mu = 20$ and $\mu_\kappa = 120$, the rate of the multipliers is $\tau = 0.04$, and where $\hat{x}_e > 0.05$ the spacing is constrained with a margin, $g_{\text{s},e} \leq -0.01$. The random seed of the network is 0 unless stated otherwise.

### *4.1. Double-clamped beam*

The beam is 600 mm long and 100 mm high, clamped at both ends and loaded at the middle of its upper edge (Fig. **9**). The load $F = 1000$ N per mm of thickness is spread over 4 mm of the edge. The structure fills $V_0 = 35\%$ of the domain, and at most $V_{\text{f}} = 30\%$ of the structure is fiber. The filter radius is $r_{\text{min}} = 3$ mm.

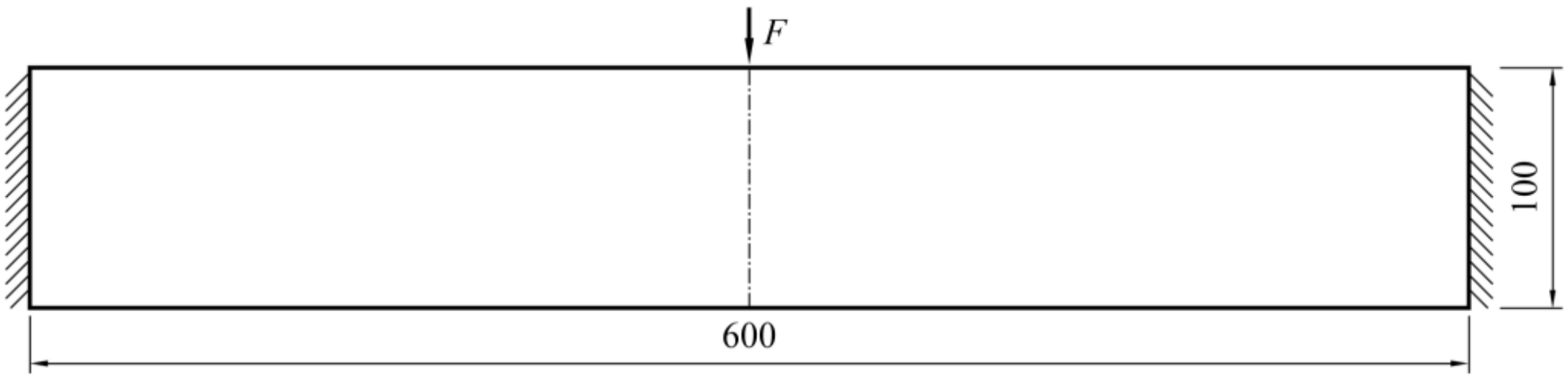

**Fig. 9.** Double-clamped beam: design domain (mm), supports, and load. Dash-dotted line: plane of symmetry.

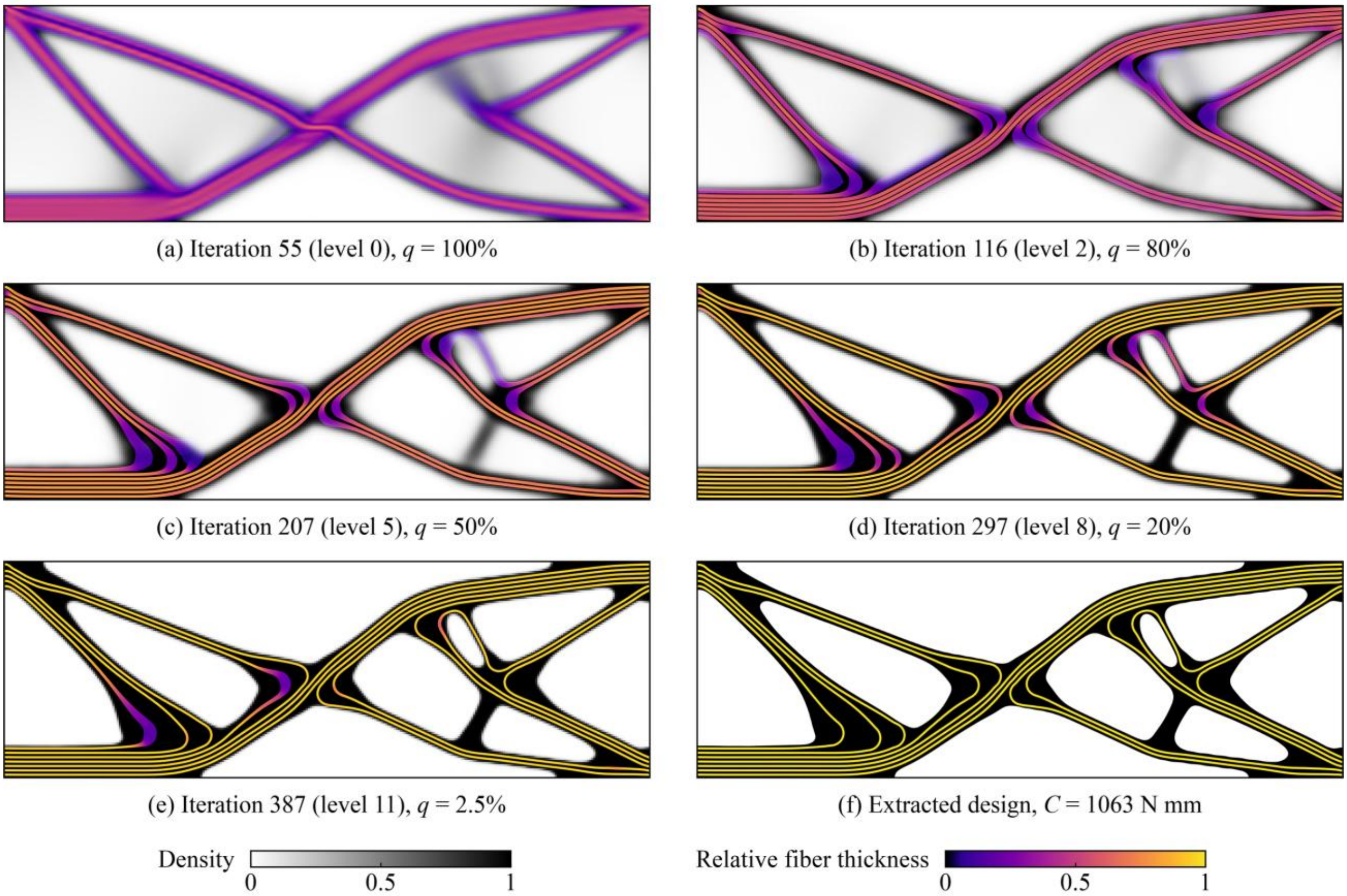

**Fig. 10.** Double-clamped beam, right half: density and fiber at the end of five levels, and the extracted design. Fibers are drawn as in Fig. **5**.

Fig. **10** shows the design at five levels, over which the fibers gradually become discrete. The relaxed design already contains the chords, the diagonals, and their joint (Fig. **10**(a)). The fibers first gather in the chords and struts, which have clear edges at $q = 20\%$ (Fig. **10**(d)). Matrix and fibers develop together. For example, the strut beside the small void near the clamp is faint at $q = 50\%$ and solid at 20%, and its fiber is complete at the end (Fig. **10**(c)–(e)). The isolated loops are completed last (Fig. **10**(e) and (f)).

As shown in Fig. **11**, both fields become discrete together, and the extracted design approaches the optimization model. The resulting sharpness rises to 6.6 for the density and 24 for the fiber (Fig. **11**(b)). The sharpness at a given level differs between the designs, although all of them follow the same sequence of levels. At $q = 10\%$, $\beta_x$ lies between 3.8 and 6.2 and $\beta_\psi$ between 8.8 and 18. After level 0 the compliance of the optimization model stays between 1046 and 1094 N mm (Fig. **11**(c)). The extracted design satisfies all constraints from level 6 on, where it is 2% more compliant than the model. At level 11, where the optimization terminates after 387 iterations, the difference is 1%. It stays small because the smeared fiber already follows the contours of one path function and respects their spacing.

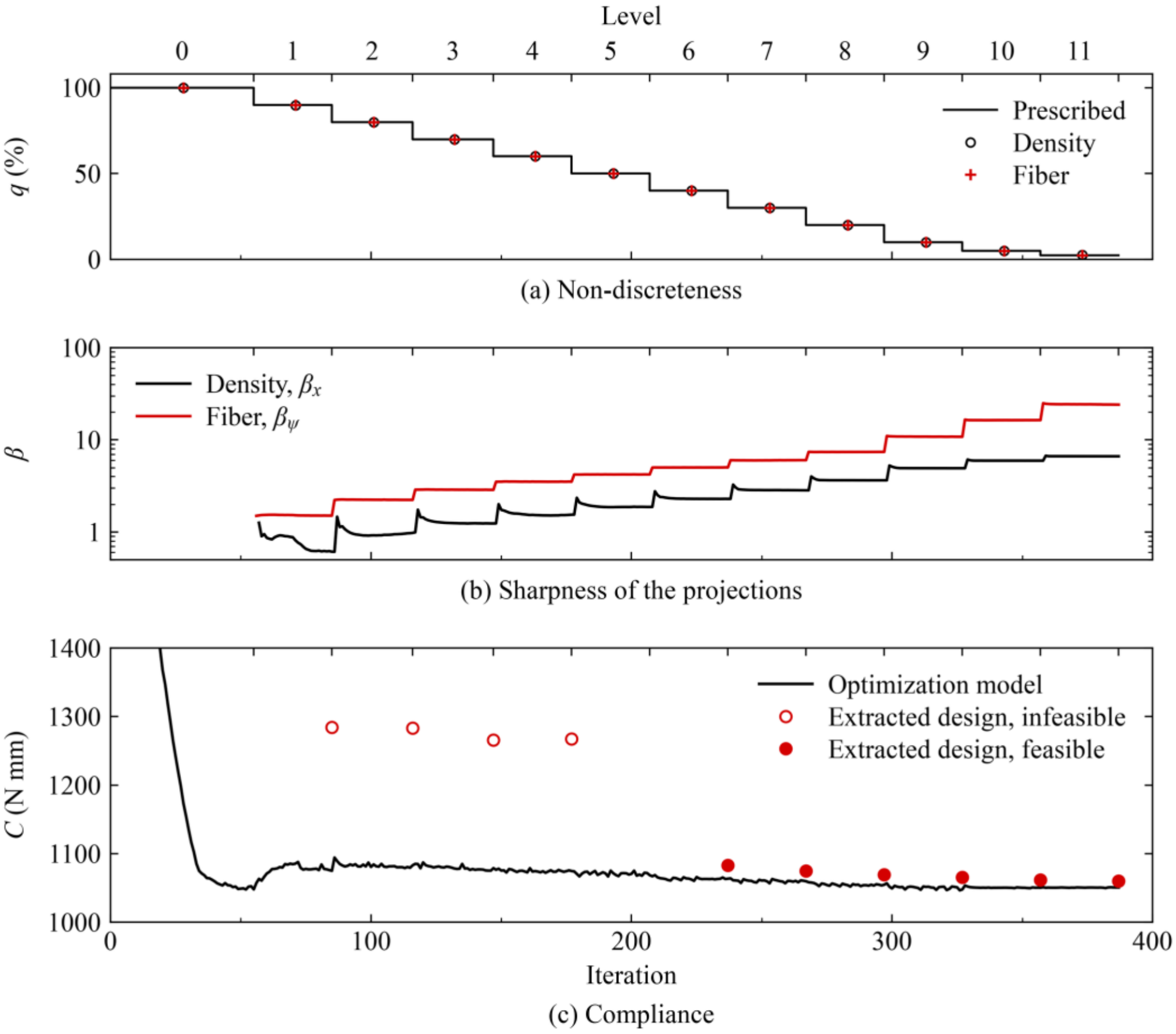

**Fig. 11.** Double-clamped beam: optimization history. (a) Non-discreteness, prescribed and reached by the density and by the fiber. (b) Sharpness of the two projections that follows from it. (c) Compliance of the optimization model and of the designs extracted at the end of the levels, on elements of 1 mm.

Fig. **12** shows the final design. It has 17 continuous fibers, 6.29 m long in total, which fill 29.9% of the structure. Its compliance is $C = 1063$ N mm. Twelve fibers start and end at the clamps, and five are closed. The design makes full use of the manufacturing limits. All turns of more than 60° have radii between 5.0 and 5.7 mm (Fig. **12**(b)–(d)), and along 70% of their length the fibers have a neighbor within $1.05h$.

As shown in Fig. **13**, the fibers follow the load paths. Fibers in tension (red) run along the lower chord, through the joint of the diagonals, and up to the upper corners of the clamps. Struts in compression (blue) carry the load from the middle down to the fibers in tension and from the joint to the lower corners. Where tension and compression meet, fibers turn back, their stress passes through zero (gray), and they transfer the force to their neighbors.

As shown in Fig. **14**, three random seeds of the network lead to nearly the same design. The main members are the same, but the 17 or 18 fibers are connected differently at the joint of the diagonals and at the joints beside it. The compliances of 1063, 1089, and 1076 N mm differ by at most 2.4%. All three start from the flow field (Section 3.1), and their initial path functions differ by less than 0.1 in the root mean square, a tenth of the distance between two fibers.

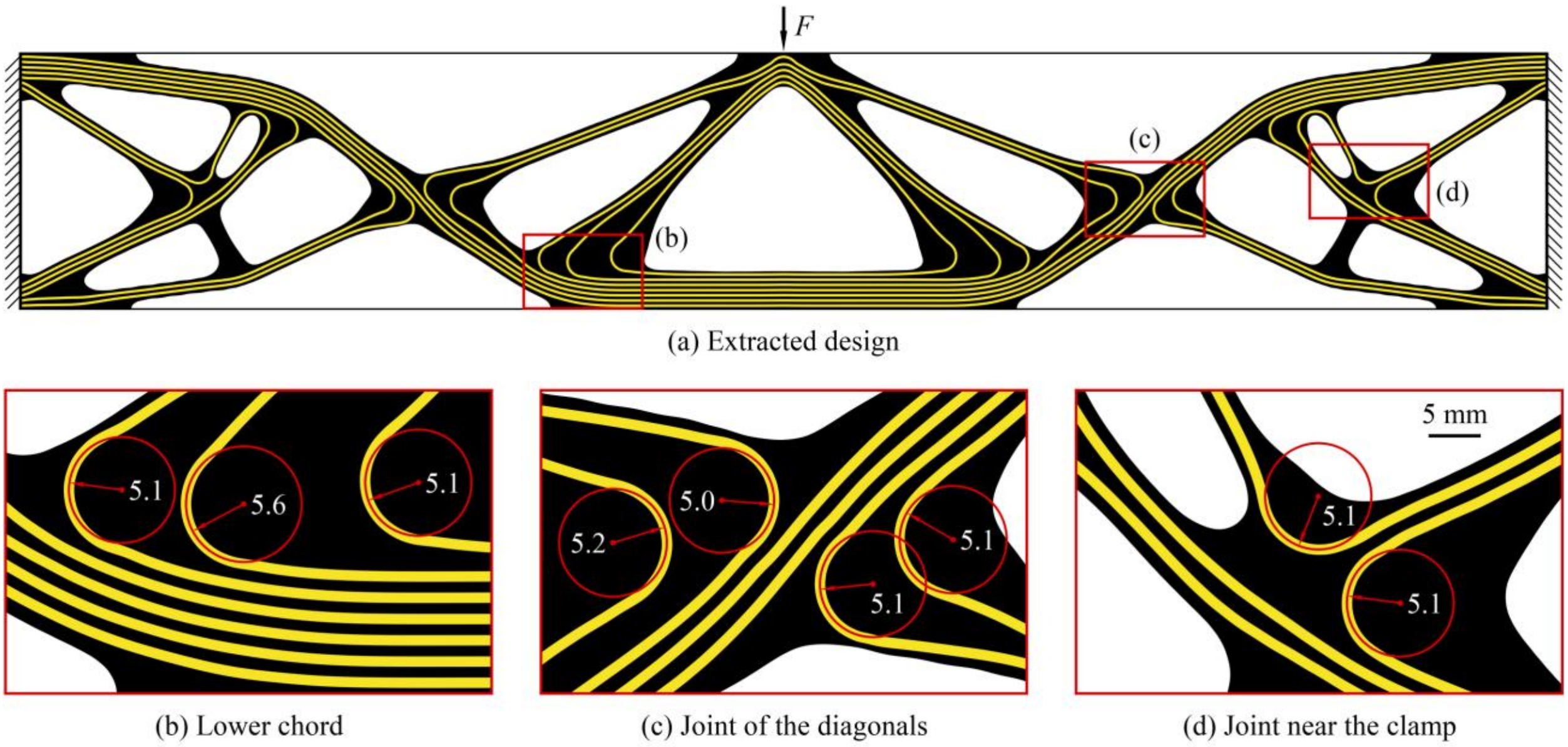

**Fig. 12.** Final design of the double-clamped beam. (a) Whole beam. (b)–(d) Windows of (a), with the circle of curvature at the sharpest point of every turn and its radius in mm.

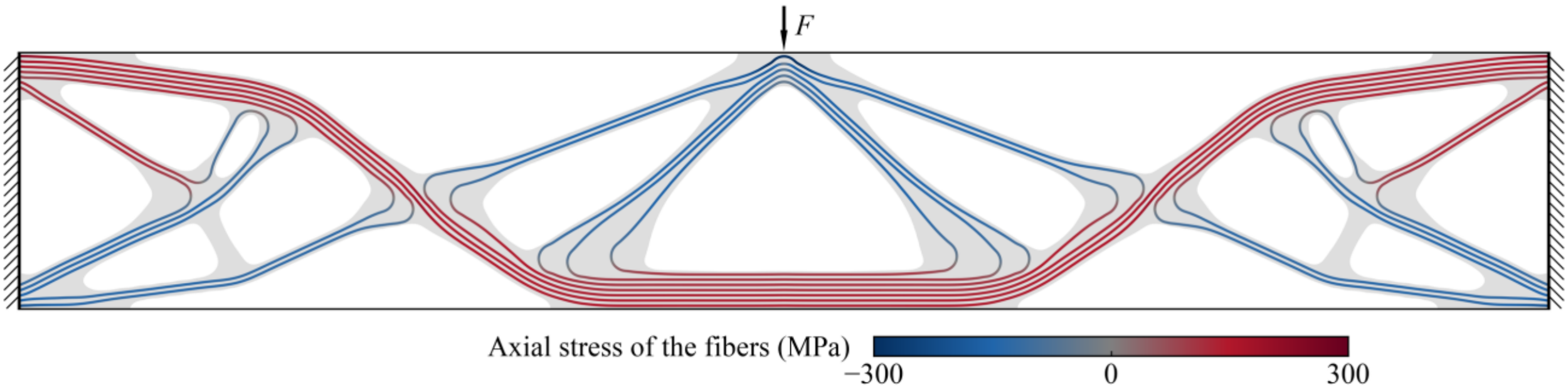

**Fig. 13.** Axial stress of the fibers in the design of Fig. **12**, from a finite element analysis that resolves every fiber with four elements across its width. Red: tension, blue: compression. The color scale ends at 300 MPa.

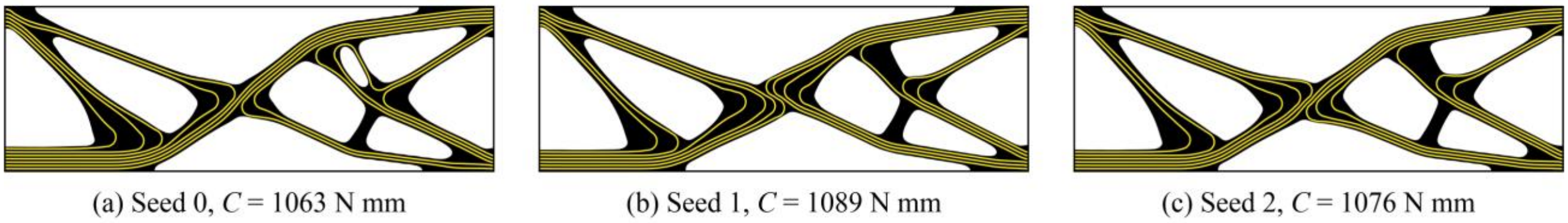

**Fig. 14.** Double-clamped beam, right half: final designs for three random seeds of the network.

Fig. **15** and Table **1** show the influence of three inputs: the fiber volume, the filter radius, and the minimum radius. The fiber volume governs the stiffness. With 20% instead of 30% fiber, the beam is 26% more compliant, and with 35% it is 7% less compliant (Fig. **15**(a) and (b)). The number of fibers is 11, 17, and 20 for 20, 30, and 35% fiber. A larger filter radius gives a simpler topology. As the radius increases from 2 to 5 mm, the number of enclosed voids in the whole beam falls from 15 to 5, while the compliance rises by 4% (Fig. **15**(c) and (d)). The minimum radius determines the shape of the loops. As it increases from 2 to 10 mm, narrow loops that reach far into the joints become wide arcs, and the compliance rises by 8% (Fig. **15**(e) and (f)). Relative to the relaxed design, which is the same for all three radii, the compliance changes by −1.3, +1.2, and +6.9%.

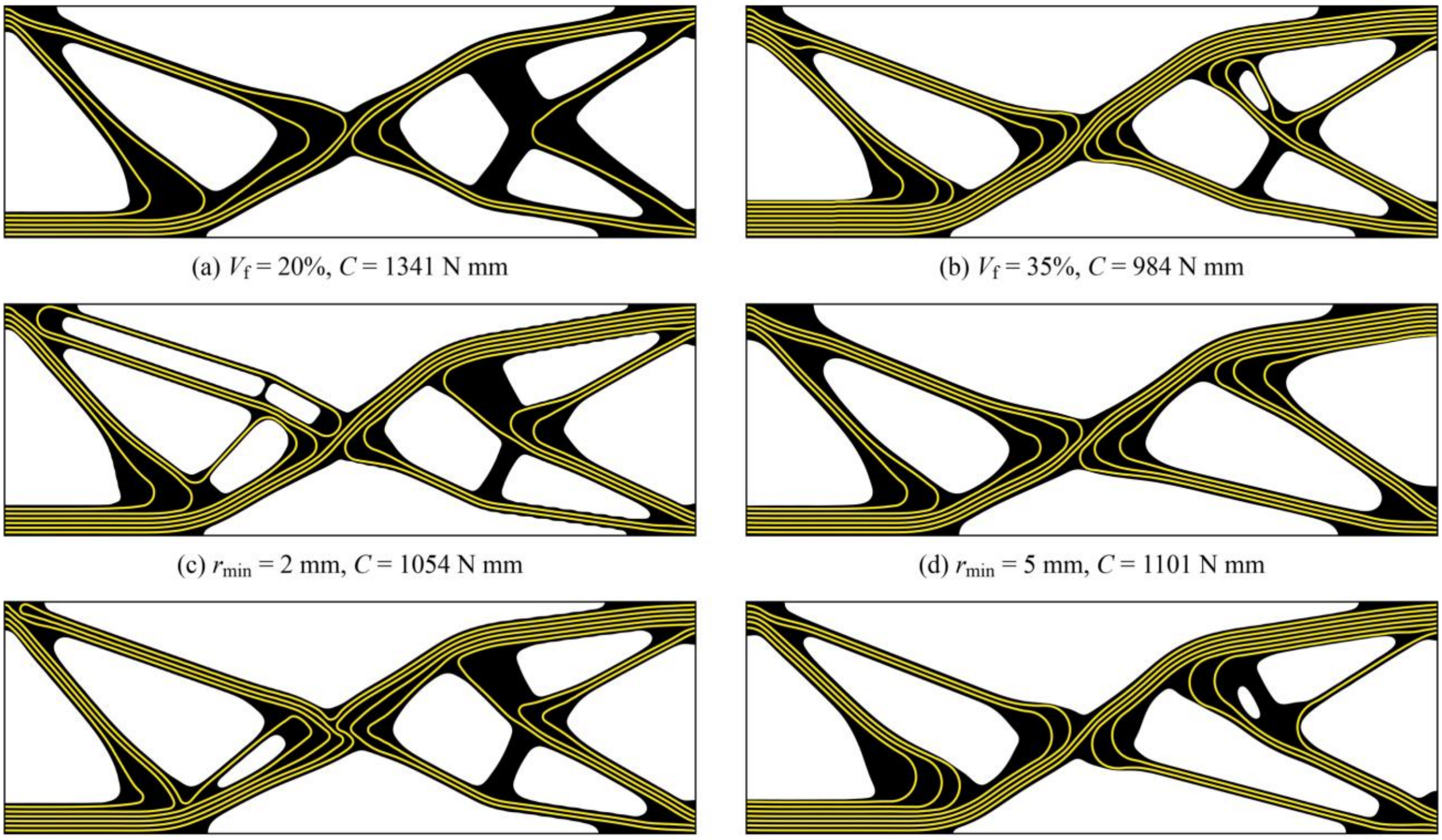

(a) $V_f = 20\%$, $C = 1341$ N mm

(b) $V_f = 35\%$, $C = 984$ N mm

(c) $r_{min} = 2$ mm, $C = 1054$ N mm

(d) $r_{min} = 5$ mm, $C = 1101$ N mm

(e) $R = 2$ mm, $C = 1037$ N mm

(f) $R = 10$ mm, $C = 1124$ N mm

**Fig. 15.** Double-clamped beam, right half: influence of the fiber volume fraction $V_f$, the filter radius $r_{min}$, and the minimum turning radius $R$. One input is varied at a time. Reference (Fig. **10**(f)): $V_f = 30\%$, $r_{min} = 3$ mm, $R = 5$ mm.

The prescribed values are met. The fiber fills 20.0, 29.9, and 35.0% of the structure for $V_f$ = 20, 30, and 35%, and the turns of more than 60° have radii between 2.0 and 2.4 mm, 5.0 and 5.7 mm, and 9.8 and 10.2 mm for $R$ = 2, 5, and 10 mm. The theoretical maximum of $V_f$ is $w/h = 50\%$, where the lanes fill the entire structure. We recommend at most about 70% of this maximum, here 35%, because members are rarely a multiple of $h$ wide and fibers that turn back leave matrix between their arms.

**Table 1**
Double-clamped beam: influence of the inputs and of the random seed.

| Design | $V_f$ (%) | $r_{min}$ (mm) | $R$ (mm) | $C$ (N mm) | Change | Against relaxed | Sharpest turn (mm) | Fibers | Length (m) |
|---|---|---|---|---|---|---|---|---|---|
| Reference | 30 | 3 | 5 | 1063 | – | +1.2% | 5.0 | 17 | 6.29 |
| Fiber volume | 20 | 3 | 5 | 1341 | +26.1% | +1.6% | 5.2 | 11 | 4.20 |
| Fiber volume | 35 | 3 | 5 | 984 | −7.4% | +0.2% | 4.9 | 20 | 7.34 |
| Filter radius | 30 | 2 | 5 | 1054 | −0.9% | +1.5% | 4.9 | 18 | 6.29 |
| Filter radius | 30 | 5 | 5 | 1101 | +3.6% | +0.8% | 5.0 | 18 | 6.29 |
| Minimum radius | 30 | 3 | 2 | 1037 | −2.4% | −1.3% | 2.0 | 16 | 6.27 |
| Minimum radius | 30 | 3 | 10 | 1124 | +5.7% | +6.9% | 9.8 | 17 | 6.20 |
| Reference, seed 1 | 30 | 3 | 5 | 1089 | +2.4% | +2.5% | 5.0 | 18 | 6.29 |
| Reference, seed 2 | 30 | 3 | 5 | 1076 | +1.2% | +1.7% | 5.1 | 18 | 6.28 |

Change: compliance relative to the reference. Against relaxed: final design relative to the relaxed design of the same run, on the optimization mesh. Percentages are computed from unrounded compliances. Fibers and their length are those of the whole beam. Tolerance on the radius: Appendix A.

## *4.2. MBB beam*

The MBB beam is 600 mm long and 100 mm high, simply supported and loaded at the middle of its upper edge (Fig. **16**(a)). The load $F = 1000$ N per mm of thickness is spread over 4 mm of the edge. The structure fills $V_0 = 50\%$ of the domain, and at most $V_{\mathrm{f}} = 30\%$ of the structure is fiber. The filter radius is $r_{\mathrm{min}} = 3$ mm.

Fig. **16** shows the comparison of the sequential and the concurrent optimization. Concurrent optimization makes the beam about 10% stiffer than sequential optimization. The latter follows a common procedure [9], in which the topology is first optimized for the matrix alone, with the same volume and filter, and then kept fixed. The toolpaths start from the flow field on this topology and are optimized with the same program, constraints, levels, and stopping criterion. Both designs satisfy all constraints and contain nearly the same amount of fiber (29.6% and 29.8% of the structure), but the concurrent one is 10.7% stiffer. The sequential design is the stiffest feasible final design of three runs with different step sizes of the path function, whereas the concurrent design comes from a single run. Compared with the feasible designs of all levels of the three runs, the advantage is still 9.5%, four times the spread between the random seeds (Section 4.1).

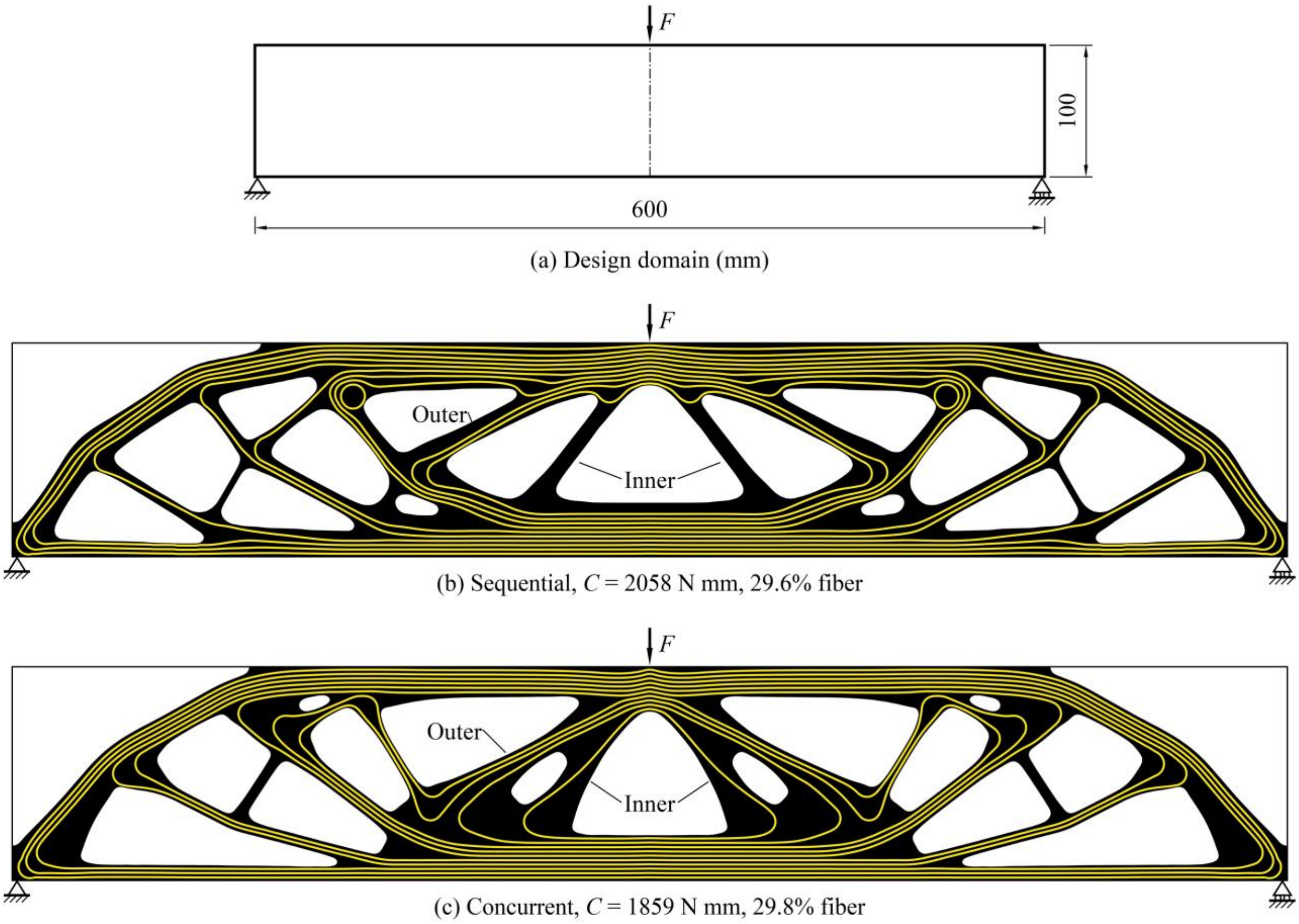

**Fig. 16.** MBB beam. (a) Design domain (mm), supports, and load. (b), (c) Final designs of the sequential and of the concurrent optimization.

The gain arises where topology and toolpaths interact. The chords contribute almost the same to the compliance of both designs, 1440 and 1442 N mm. The difference stems from the region between the chords, that is, the middle half of the height with the struts: 618 N mm in the sequential design, 417 N mm in the concurrent one. A topology designed without fibers has struts that fibers can hardly enter. Of the two struts on each side of the load, marked in Fig. **16**, the inner one carries no fibers and the outer one carries two (Fig. **16**(b)). In the concurrent design, struts and fibers develop together, and the same struts carry one and three (Fig. **16**(c)).

Fig. **17** shows the history of both optimizations. From level 8 on, where it first satisfies all constraints, the concurrent design is stiffer than every design of the sequential run. The sequential toolpaths are feasible from level 3 on, since their matrix is discrete from the start. Both runs continue until the fibers are discrete and the same criterion is met.

The advantage is present from the beginning. In the relaxed state, the concurrent design is already 10 to 13% stiffer than those of the three sequential runs, although their matrix is sharp and their smeared fiber has been optimized for it. At every later level its model is 11 to 16% stiffer (lines in Fig. **17**).

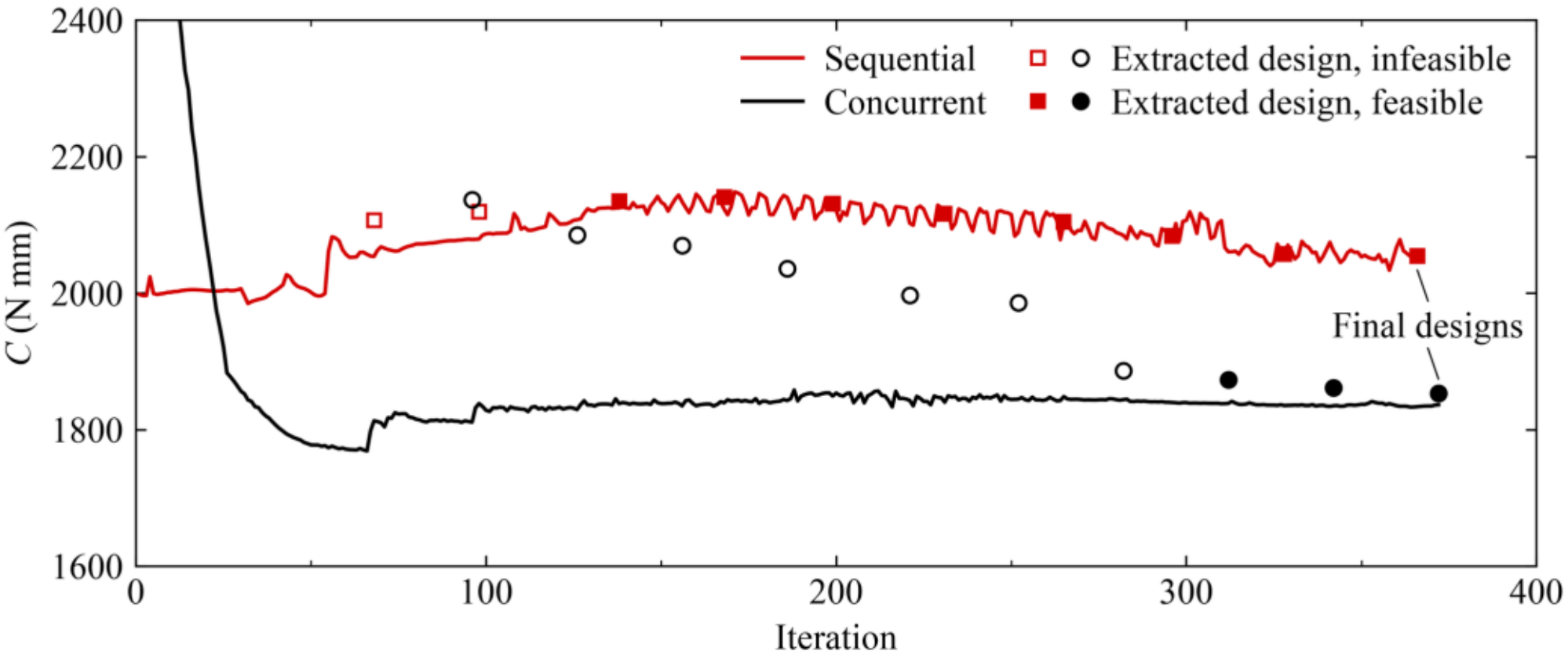

**Fig. 17.** MBB beam: history of the sequential and of the concurrent optimization. Lines: optimization models. Symbols: designs extracted at the end of levels 1 to 10 (elements of 1 mm). For the sequential optimization, the iterations of the toolpaths are counted.

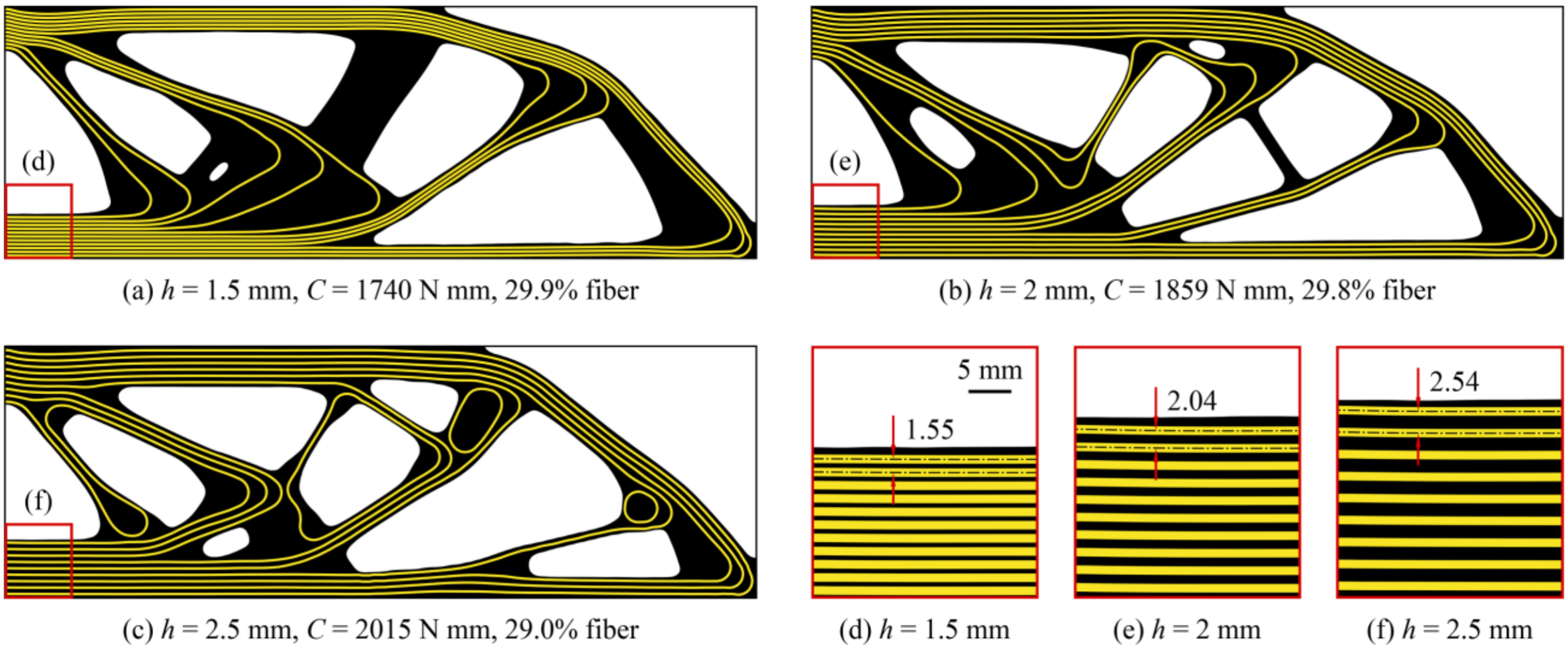

**Fig. 18.** MBB beam: influence of the minimum spacing $h$. (a)–(c) Final designs, right half. (b) is the design of Fig. **16**(c). (d)–(f) Lower chord at midspan in the windows of (a)–(c), with the distance between the two upper fibers in mm.

Fig. **18** shows the beam for $h$ = 1.5, 2, and 2.5 mm, with all other inputs unchanged. Where fibers run side by side, the prescribed spacing is reached (Fig. **18**(d)–(f)). Over 66 to 72% of their length, the fibers have a neighbor within $1.05h$. The smallest distance between fibers is within 2% of the prescribed one.

The smaller the minimum spacing, the slimmer the fiber groups in the chords and the longer the lever arm between them, which is 83, 79, and 77 mm at midspan (Fig. **18**(a)–(c)). The compliance changes accordingly, by −6% and +8% relative to $h = 2$ mm. The final designs are 3.7, 4.8, and 6.4% more compliant than the relaxed ones.

### *4.3. L-bracket*

A re-entrant corner, the inner corner of the L, lies between the load and the clamp (Fig. **19**(a)). The bracket is clamped at its upper end and loaded at the upper right corner of its lower arm. The load $F = 1000$ N per mm of thickness is spread over 4 mm of the edge. The structure fills $V_0 = 40\%$ of the domain, and at most $V_\mathrm{f} = 30\%$ of the structure is fiber. The filter radius is $r_\mathrm{min} = 4$ mm.

As shown in Fig. **19**, the relaxed design already has the members of the final one, with fibers in compression around the outer side, fibers in tension above the inner corner, and a web that fans out from this corner. The fibers along the two sides become discrete first, and the turns last (Fig. **19**(c)–(e)). The extracted design satisfies all constraints from level 6 on, and at level 11, where the optimization terminates after 385 iterations, it differs from the optimization model by 0.3% (Fig. **20**(e)).

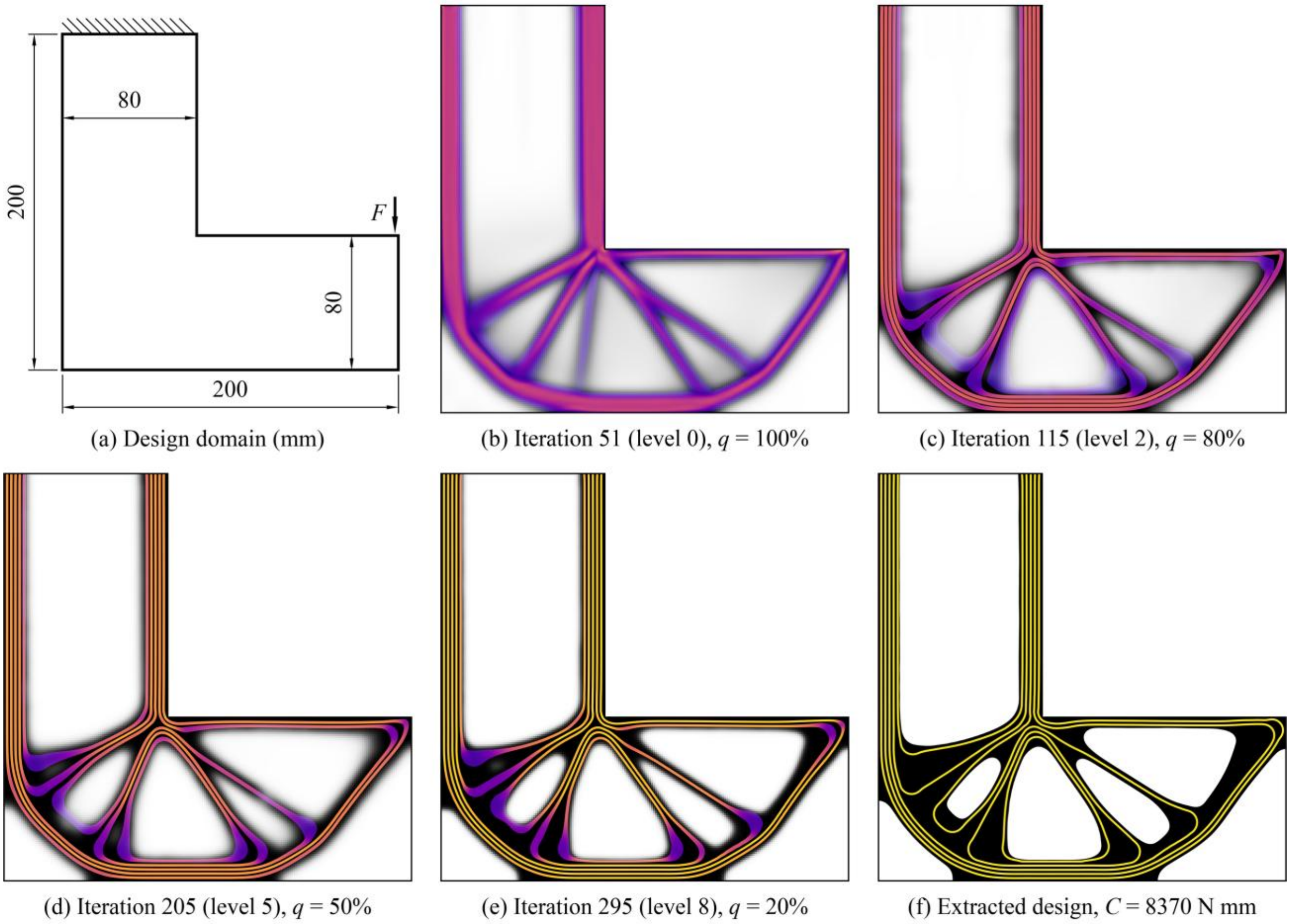

**Fig. 19.** L-bracket. (a) Design domain (mm), support, and load. (b)–(e) Density and fiber at the end of four levels. (f) Extracted design. Colors as in Fig. **10**.

Fig. **20** shows the final design. The same continuous fibers run through the compression side, the web, and the tension side. The design consists of seven fibers, 3.06 m long in total, with $C = 8370$ N mm. Two are closed, and five join the two sides of the clamp. Each of these five runs down the outer side in com-

pression and returns along the inner side in tension (Fig. **20**(b)). Two of them run around the whole bracket and turn at the load. The other three turn earlier and cross the web in tension, one of them three times, before they pass the inner corner and run up to the clamp. The sharpest turns, at this corner and at the load (Fig. **20**(c) and (d)), have the minimum radius.

Fig. **21** compares the optimized toolpaths with standard infill patterns for the same topology, so that only the toolpaths differ. The patterns are horizontal lines, vertical lines, and offsets of the boundary, as in [21], and lines at ±45° in alternating layers. All five designs contain the same length of fiber to within 1%, 3.06 to 3.09 m in every layer, which sets the distance between the straight lines to 2.8 to 3.0 mm. Each pattern is represented by its stiffest variant, out of more than 200 arrangements of the straight lines and nine distances between the first two offset rings. In the joints, a third ring brings the length to that of the optimized design.

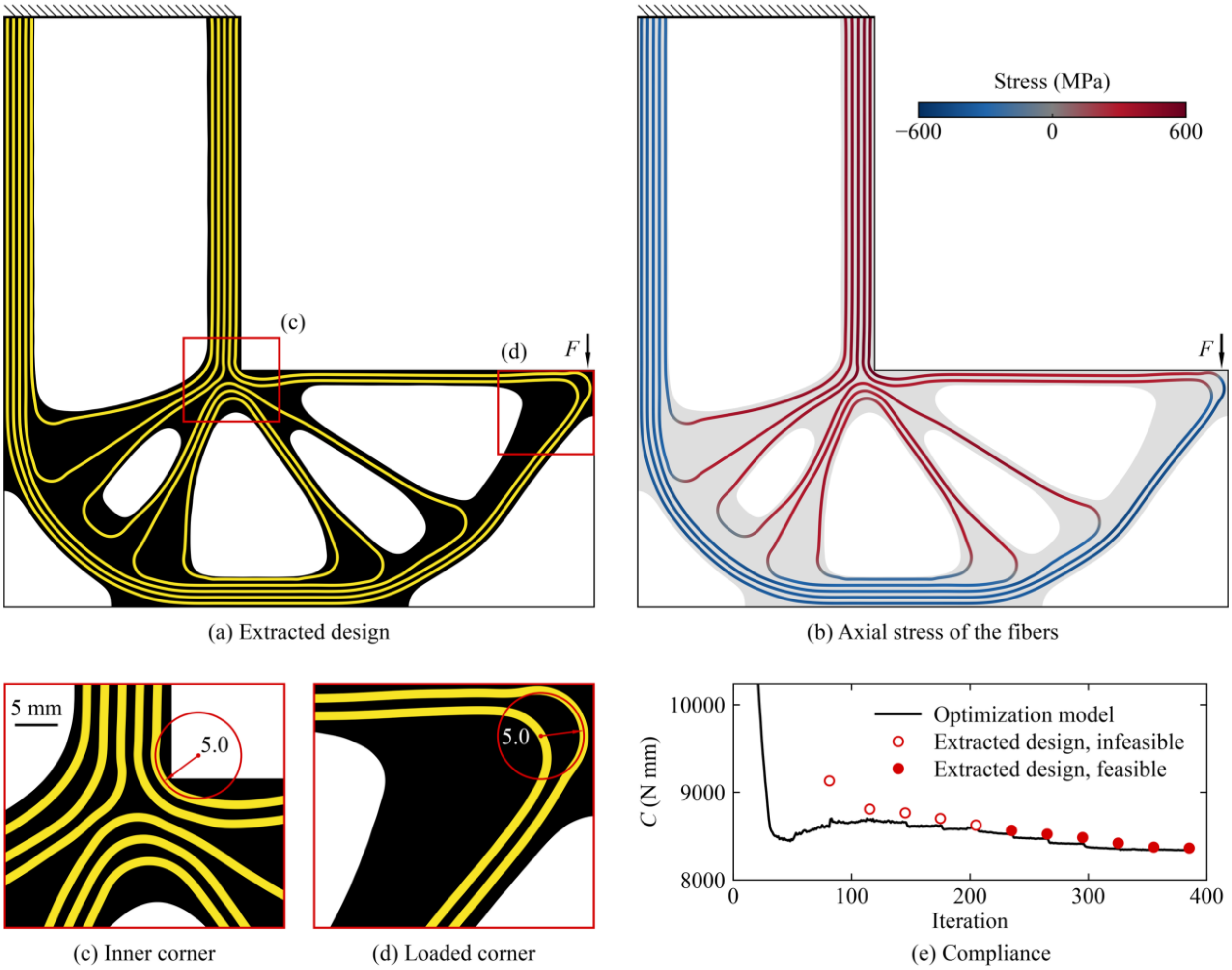

**Fig. 20.** Final design of the L-bracket. (a) Design, clamp, and load. (b) Axial stress of the fibers (red: tension, blue: compression). The color scale ends at 600 MPa. (c), (d) Windows of (a), with the circle of curvature at the sharpest turn and its radius in mm. (e) Compliance of the optimization model and of the designs extracted at the end of the levels, on elements of 1 mm.

All five are analyzed with resolved fibers, each with its true width $w = 1$ mm, on elements of 0.25 mm. This model, which Table **2** uses as well, gives 8406 N mm for the optimized design, 0.4% more than the 8370 N mm of the model in which every fiber is spread over its lane of width $h = 2$ mm. In the optimized design, the fibers fill 30% of the structure and store 79% of the strain energy.

With the optimized toolpaths, the bracket is 321%, 137%, and 286% stiffer than with horizontal lines, vertical lines, and lines at ±45°, respectively, and 26% stiffer than with boundary offsets. Straight lines cross most members at an angle and end at their edges (Fig. **21**(b)–(d)). Horizontal lines run across the two members of the upper arm and hardly stiffen them. With these lines, the largest displacement is 37.1 mm, compared with 46.3 mm without fiber and 8.6 mm with the optimized toolpaths. Vertical lines reinforce the upper arm but contribute little to the stiffness of the lower one.

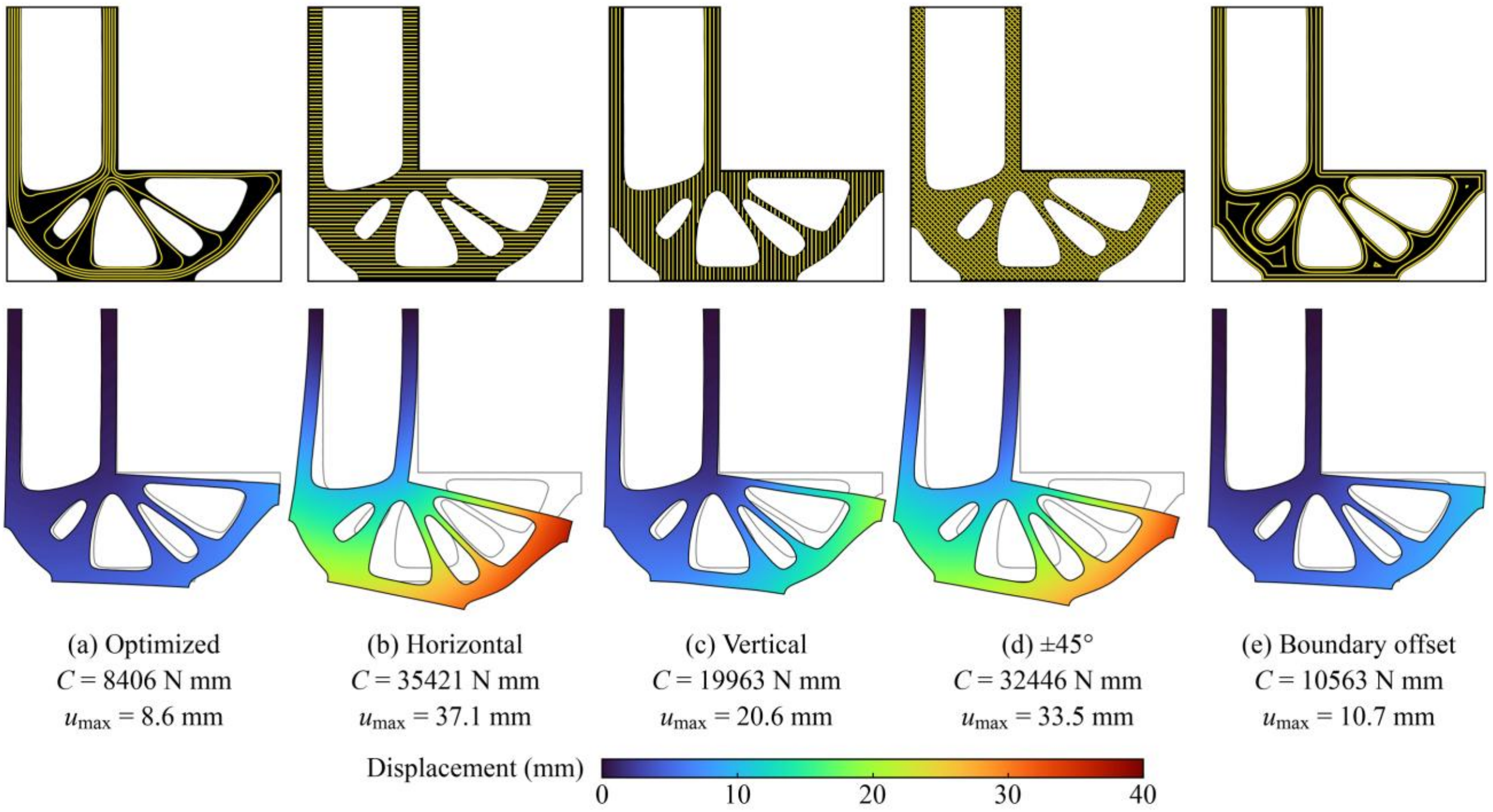

**Fig. 21.** L-bracket: optimized toolpaths and standard infill patterns with the same topology and fiber length. Upper row: fibers, in (d) of two layers. Lower row: displacement, drawn on the deformed bracket at true scale. Gray: undeformed bracket. $C$ and the largest displacement $u_{max}$ are from a linear analysis with resolved fibers. Support and load as in Fig. **19**(a).

Boundary offsets follow every member, but they spread the fiber evenly along all edges, and at the joints much of the force has to be transferred from ring to ring through the matrix (Fig. **21**(e)). The optimized fibers concentrate where the forces are large, five instead of four in each member of the upper arm, and run through the joints from one member to the next (Fig. **21**(a)).

Only the optimized toolpaths meet the manufacturing requirements. The straight lines consist of at least 133 separate segments per layer, compared with seven continuous fibers, and about nine tenths of these segments are shorter than 45 mm, the minimum length that a commercial printer requires [59]. The offset rings turn more sharply than $R$ at more than 30 places, at the corners and joints of the bracket.

To examine whether a printer can process the design of Fig. **20** without modification, this design is converted to G-code for two nozzles, with the temperatures and speeds of the machine used in [22]. A second program then rebuilds matrix and fibers move by move from the G-code alone (Fig. **22**(a)), and the rebuilt bracket is analyzed with finite elements.

The extracted toolpaths are transferred to the G-code point by point (Fig. **22**(c)). The bracket has 40 layers of 0.125 mm with the same seven fibers, plus four layers of plain matrix below and four above [59]. In every layer, the matrix is deposited first. Its beads run parallel to the edges and leave a groove for each fiber, into which the fiber is then pressed (Fig. **22**(b)), as in [60].

The rebuilt bracket confirms the design. Its compliance is 0.4% higher, because the round beads of the matrix leave small gaps in corners (Table **2**). The fibers lie within 0.02 mm of the extracted toolpaths and respect the minimum radius and spacing. The shortest one is 184 mm long, four times the minimum length of 45 mm. The design also tolerates the placement errors measured on printed structures [19], 90% of which are within 0.3 mm. They increase the compliance by only 0.4 to 0.8%. From the optimized contours to the G-code, every fiber remains continuous, and the stiffness of the relaxed design is preserved: 8476 N mm for the relaxed design and 8436 N mm for the rebuilt bracket.

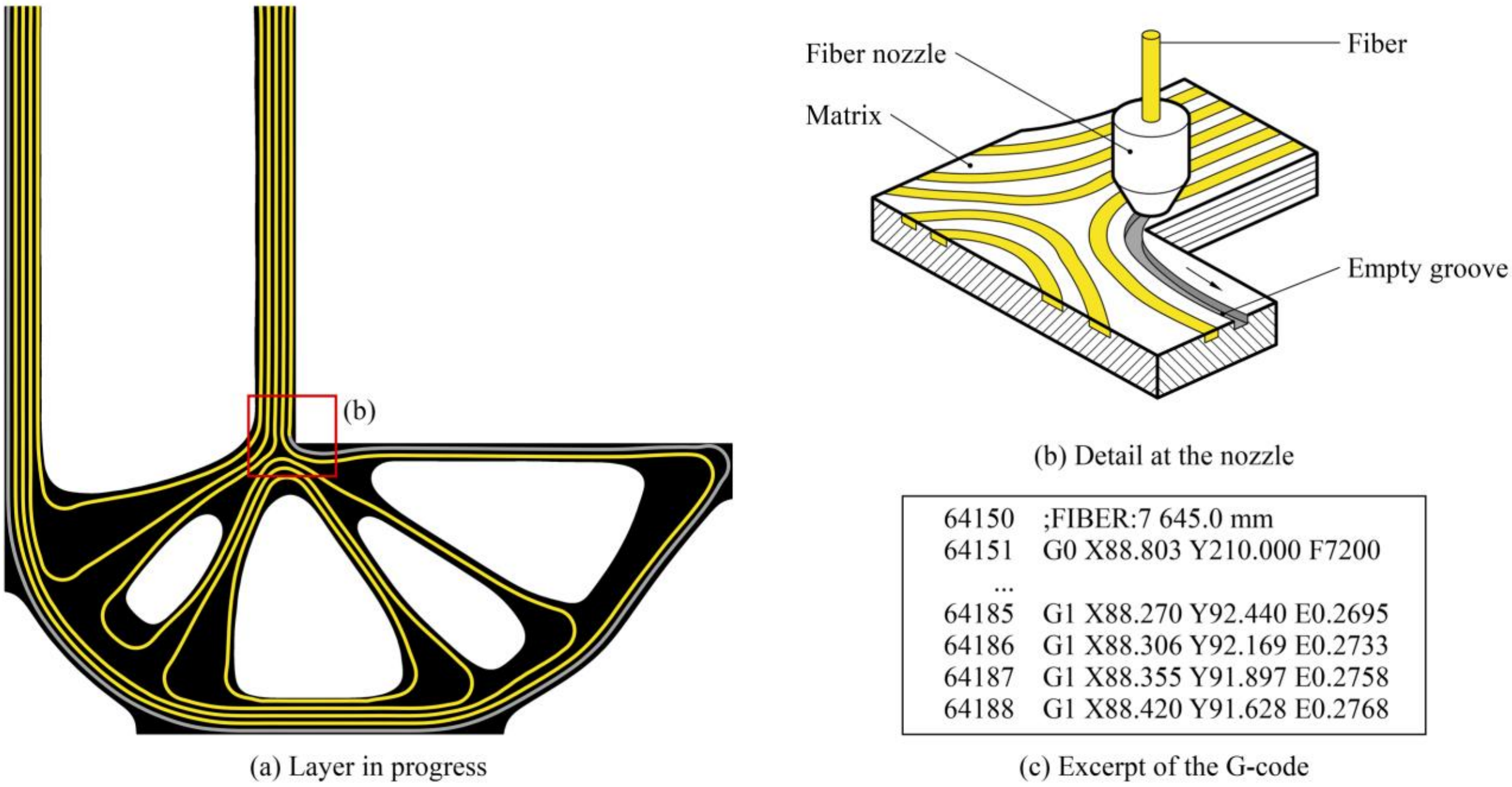

**Fig. 22.** From the design to the G-code (L-bracket). (a) First layer with fibers, rebuilt from the G-code alone. Gray: grooves that are still empty. (b) Window of (a): the nozzle presses the fiber into its groove (heights not to scale). (c) The lines of the G-code for this position.

**Table 2**
L-bracket: manufacturing requirements, design, and bracket rebuilt from the G-code.

| | Required | Design | Rebuilt from the G-code |
|---|---|---|---|
| Minimum turning radius (mm) | $\geq 5$ | 5.0 | 5.0 |
| Minimum distance between fibers (mm) | $\geq 2$ | 2.0 | 2.0 |
| Shortest fiber (mm) | $\geq 45$ | 185 | 184 |
| Fiber (% of the structure) | $\leq 30$ | 29.9 | 29.9 |
| Gaps in the matrix (% of the structure) | – | 0 | 1.0 |
| Compliance, fibers resolved (N mm) | – | 8406 | 8436 |

Tolerances: Appendix A.

## 5. Conclusions

This study has presented a concurrent optimization of topology and continuous-fiber toolpaths that relaxes entire fibers. Each fiber narrows from a smeared ribbon to its final width with a constant amount of material. Even while smeared, it adds stiffness, consumes the fiber budget, and occupies space, and the relaxed design already shows the main members of the final one. During the optimization, one number per level prescribes how far matrix and fibers still are from a discrete design, so that both become discrete at the same pace. A traditional density-based method optimizes the matrix. The fibers are contours of a neural field, because closely spaced fibers can only move together.

Concurrent optimization makes the MBB beam about 10% stiffer than the best design from three sequential runs that optimize the topology first, without fiber, and the toolpaths afterward. The difference lies between the chords, where struts and fibers develop together, and it is already present while the fiber is still smeared. Optimizing the toolpaths afterward could not compensate for this difference. With optimized toolpaths, the L-bracket is 26% stiffer than with boundary offsets of the same length, because its fibers concentrate where the forces are large and run through the joints.

All thirteen concurrent designs satisfy the manufacturing constraints on fiber budget, spacing, and turning radius, with one set of algorithm settings. They are print-ready, as no fiber ends inside the matrix or leaves it and each becomes one toolpath. From the relaxed to the final design, the compliance changes by −1.3 to +6.9%. A finite element model of the L-bracket, rebuilt from its G-code alone, matches the stiffness of the design to within 0.4%.

We have studied the stiffness of planar, linear elastic structures with identical layers under one load case. The toolpath problem is not convex, and every run starts from a flow field along the principal stresses. Starting from this field, three random seeds lead to nearly the same double-clamped beam, within 2.4% in compliance. In future work, a strength criterion can be incorporated into the framework as an additional constraint, so that the optimized structures are not only stiff but also resistant to failure of the fibers, the matrix, and the interface between them.

## CRediT authorship contribution statement

**Tao Xu:** Conceptualization, Methodology, Software, Validation, Formal analysis, Investigation, Data curation, Writing – original draft, Visualization. **Xiaodong Huang:** Conceptualization, Resources, Writing – review & editing, Supervision, Project administration, Funding acquisition.

## Declaration of competing interest

The authors declare that they have no known competing financial interests or personal relationships that could have appeared to influence the work reported in this paper.

## Acknowledgments

Both authors were supported by the Australian Research Council through the Discovery Projects scheme (DP260101084). The first author, Tao Xu, thanks colleagues in the Advanced Intelligent Metamaterials and Structures (AIMS) group for helpful discussions on continuous-fiber 3D printing.

## Appendix A. Extraction of the toolpaths

The extraction turns the contours of $\psi$ into toolpaths that a machine can follow. It is purely geometric. Every contour becomes an elastic line, a chain of points $\mathbf{x}_i$ at a distance of 0.25 mm. The line is attached to its contour and deviates from it only where a constraint acts (Fig. **A.1**(a)–(d)). Closed contours shorter than $2\pi R$ are omitted, because they would require a turning radius below $R$. With all lengths in mm, the points are moved so as to minimize

$$
\begin{cases}
J = \displaystyle\sum_i \omega_i \, \|\mathbf{x}_i - \mathbf{p}_i\|^2 + \mu_{\mathrm{c}} J_{\mathrm{c}} + J_{\mathrm{s}} \\
J_{\mathrm{c}} = 4 \displaystyle\sum_i \max\left(0, \, |\kappa_i| - \frac{1}{R}\right)^2 + \sum_{i,j} \max(0, \, h - \|\mathbf{x}_i - \mathbf{x}_j\|)^2 + \sum_i \max(0, \, e_0 - e_i)^2
\end{cases}
\tag{A.1}
$$

where $\mathbf{p}_i$ is the point of the contour nearest to $\mathbf{x}_i$, $\kappa_i$ the curvature over chords of 1 mm, and $e_i$ the distance from the edge of the matrix, negative outside, with $e_0 = 0.45h$. The second sum of $J_{\mathrm{c}}$ runs over the pairs of points on different lines and on distant segments of the same line. $J_{\mathrm{s}}$ is a small term that keeps the line smooth and its points evenly spaced. $J$ is minimized with a gradient method while the penalty parameter $\mu_{\mathrm{c}}$ grows, in two passes. In the first pass, only the points within $\pi R$ of a turn that is too sharp are held loosely ($\omega_i = 1$), and all others firmly ($\omega_i = 40$). The end of a loop that is too narrow moves back to where there is enough space to turn, while its neighbors stay in place. In the second pass all points are held with $\omega_i = 1$ to the lines of the first, so that all lines are adjusted together.

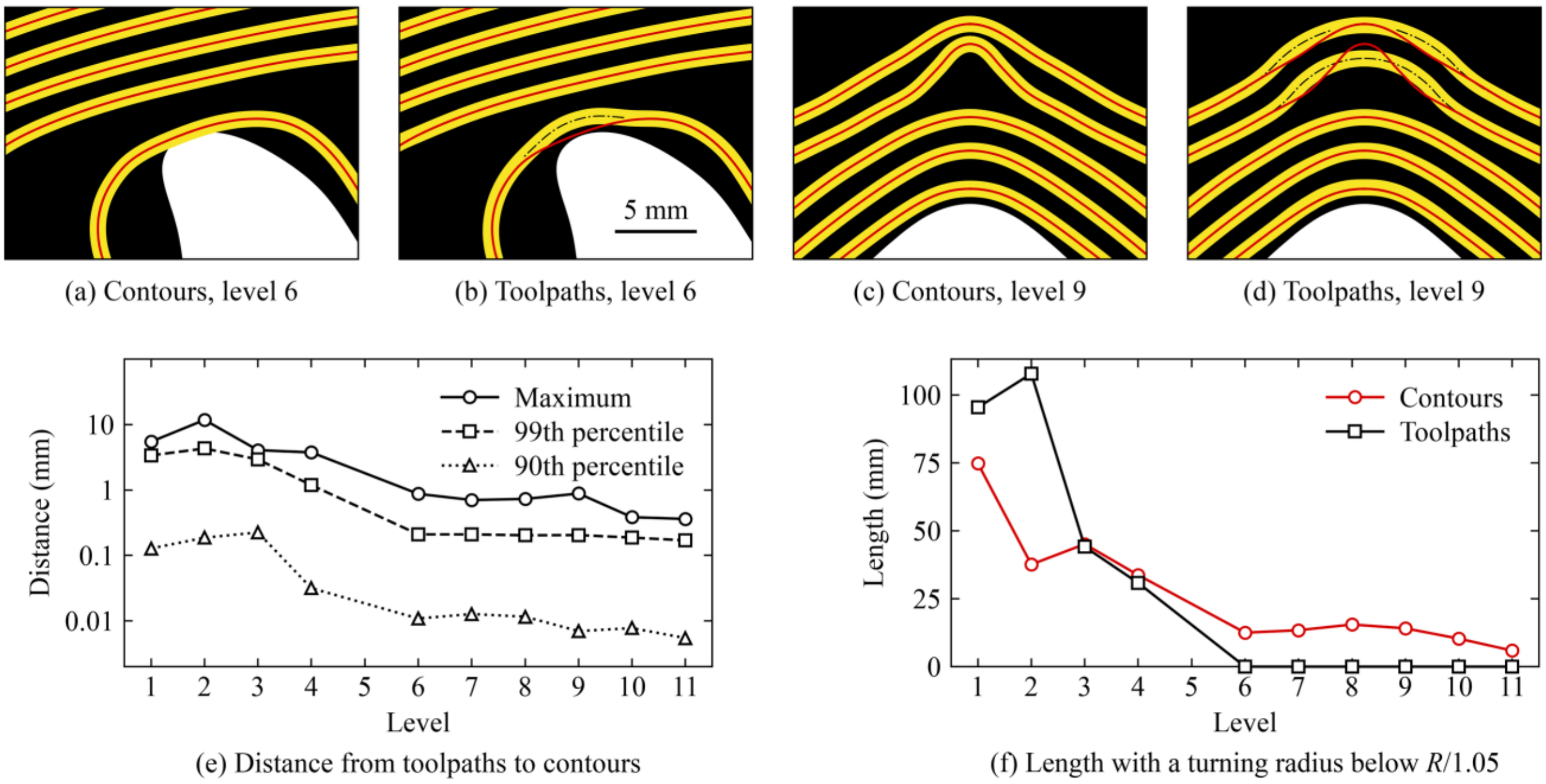

**Fig. A.1.** Extraction of the toolpaths (double-clamped beam), at the places where it moves them most: at level 6 beside a small void and at level 9 below the load. (a), (c) Fibers laid on the contours (red). (b), (d) Fibers laid on the extracted toolpaths. Dash-dotted: their center lines where they leave the contours. (e) Distance from the toolpaths to the contours over the whole beam. (f) Length with a turning radius below $R/1.05$, the limit of the check.

The toolpaths are accepted if no radius is below $R/1.05$, the lanes of width $h$ overlap on at most 2% of their area, at most a length $h$ of the center lines lies outside the matrix, no fiber ends inside it, and the fiber volume stays within its limit.

The extraction causes only small, local changes. In all thirteen final designs, the contours already lie inside the matrix and at least $0.92h$ apart, and they respect the radius $R/1.05$ over more than 99.7% of their length. The extraction moves nine tenths of this length by less than 0.1 mm. In the double-clamped beam (Fig. **A.1**), from level 6 on, nine tenths of the length stays within 0.02 mm of the contours, and the largest shift falls from 0.9 to 0.4 mm (Fig. **A.1**(e)). At these levels the contours themselves turn too sharply over 6 to 16 mm of 6.29 m, whereas the toolpaths do so nowhere (Fig. **A.1**(f)). At level 6 a contour passes a small void at a distance of 0.1 mm (Fig. **A.1**(a)), and the toolpath moves away to a distance of 1.0 mm (Fig. **A.1**(b)). At level 9, two contours below the load are 1.2 mm apart, and one of them turns with a radius of 1.4 mm (Fig. **A.1**(c)). The corresponding toolpaths have a distance of 2.0 mm and a radius of 5.1 mm (Fig. **A.1**(d)).

## Data availability

The code and the data that support the findings of this study will be made available on GitHub upon publication of this paper.

## Declaration of generative AI and AI-assisted technologies in the manuscript preparation process

During the preparation of this work the authors used Claude (Anthropic) in order to assist with drafting and language editing of the text. The authors directed this work and decided on its content. After using this tool, the authors reviewed and edited the content as needed and take full responsibility for the content of the published article.